\pdfoutput=1
\documentclass[sigconf,nonacm,balance=false]{acmart}

\setcopyright{none}
\renewcommand\footnotetextcopyrightpermission[1]{}

\usepackage{booktabs}
\usepackage{multirow}
\usepackage{array}
\usepackage{tikz}
\usetikzlibrary{positioning,arrows.meta,fit,calc,backgrounds}
\usepackage{xspace}
\usepackage{siunitx}
\newcommand{\sys}{\textsf{Nyx}\xspace}
\newcommand{\code}[1]{\texttt{#1}}
\newcommand{\cpad}{IND-CPA\textsuperscript{D}\xspace}
\newcommand{\slwe}{s_{\mathrm{lwe}}}
\newcommand{\Ring}[1]{\mathcal{R}_{#1}}
\newcommand{\softplus}{\operatorname{softplus}}
\newcommand{\unwarp}{\operatorname{unwarp}}
\makeatletter
\newcommand{\para}{\@startsection{paragraph}{4}{\z@}{.5\baselineskip \@plus 2pt \@minus 1pt}{-0.5em}{\normalfont\normalsize\bfseries}}
\makeatother
\newcommand{\tok}{\,tok/s\xspace}

\newcommand{\LargePrompts}{200}
\newcommand{\LargeTokens}{25,600}
\newcommand{\LargeTotalCompact}{36,478}
\newcommand{\LargeSteadyMs}{948.53}

\newcommand{\LargeWorstPurity}{4.5\times 10^{-6}}
\newcommand{\LargeWorstBitErr}{0.0163}

\newcommand{\LargeFheFpDis}{206}
\newcommand{\LargeFheFpPct}{0.80}
\newcommand{\LargeFheFpCI}{[0.70, 0.92]}
\newcommand{\LargeFheFpMaxGap}{2.617}
\newcommand{\LargeFheFpKL}{6.6\times 10^{-4}}

\newcommand{\LargeBfFpDis}{178}
\newcommand{\LargeBfFpPct}{0.70}
\newcommand{\LargeBfFpCI}{[0.60, 0.80]}
\newcommand{\LargeBfFpMaxGap}{0.168}

\newcommand{\LargePolyFpDis}{158}
\newcommand{\LargePolyFpPct}{0.62}
\newcommand{\LargePolyFpCI}{[0.53, 0.72]}
\newcommand{\LargePolyFpMaxGap}{2.315}
\newcommand{\LargePolyFpKL}{4.6\times 10^{-4}}

\newcommand{\LargeFhePolyDis}{124}
\newcommand{\LargeFhePolyPct}{0.48}
\newcommand{\LargeFhePolyCI}{[0.41, 0.58]}
\newcommand{\LargeFhePolyMaxGap}{0.144}
\newcommand{\LargeFhePolyKL}{2.0\times 10^{-4}}

\newcommand{\LargeFheBfDis}{252}
\newcommand{\LargeFheBfPct}{0.98}
\newcommand{\LargeFheBfCI}{[0.87, 1.11]}
\newcommand{\LargeFheBfMaxGap}{2.750}

\newcommand{\LargeFrFhePct}{67.18}
\newcommand{\LargeFrBfPct}{65.68}
\newcommand{\LargeFrExactPrompts}{79/200}
\newcommand{\LargeFrBfExactPrompts}{74/200}
\newcommand{\LargeFrPplFhe}{1.247}
\newcommand{\LargeFrPplRef}{1.246}

\newcommand{\DefTokens}{9,600}
\newcommand{\DefGlitchFlips}{3}

\begin{document}

\title[Nyx: Sub-Second Non-Interactive Homomorphic LLM Inference]{Nyx: Sub-Second Non-Interactive Homomorphic LLM Inference on a Single GPU}

\author{Sunghyeon Jo}
\affiliation{%
  \institution{QED}
  \country{\texorpdfstring{\today}{}}
}

\begin{abstract}
Fully homomorphic encryption (FHE) enables an untrusted GPU server to run
language models on private prompts without hardware trust assumptions, yet
non-interactive encrypted generation on a frozen 8-billion-parameter model has
remained far below one token per second on a single GPU. We present \sys, the
first single-GPU, zero-round FHE inference engine to exceed one token per
second on unmodified Llama-3.1-8B-Instruct with per-client keys and 128-bit
security. Starting from a single-B200 Perseus baseline at \SI{4.92}{s/tok}
(214 bootstraps and \SI{9.48}{TB} of logical memory traffic per token), two
algorithmic redesigns accelerate the 32-layer decoder $7.0\times$ to
\SI{676.3}{ms}: factoring batch-1 dense projections into a $16\times$ smaller
subring ($D=4{,}096$, $d_{\mathrm{num}}=2$) with late-conjugation BSGS and
signed-orbit parity-zeroing cuts projections $25.2\times$ with zero full-ring
rotations, while bootstrap collapse shrinks refreshes from 214 to 66 per token
without degrading 8-stage attention fidelity. To close the generation loop with
zero client round-trips, \sys pairs CKKS concentration with a discrete TFHE
programmable-bootstrap descent and quarter tournament captured in one
28,643-node CUDA graph (\SI{268.9}{ms}---$17.1\times$ faster than CutMax while
guaranteeing deterministic tie-breaking). End-to-end, \sys achieves
\SI{945.65}{ms/tok} (1.057\tok) on a single NVIDIA B200 with client-held secret
keys, \SI{7.70}{GB} of per-client public evaluation keys (zero extra CKKS
rotations, $5.8\times$ smaller than Bel-0), and \SI{57.2}{kB} per generated
token via zero-key-overhead 17-bit LWE output extraction ($146.2\times$ smaller
than audited transcripts). Every evaluation key clears 128-bit security under
the Homomorphic Encryption Standard (\code{BDGL16} $\ge 129.3$\,bits, and
\code{MATZOV} $\ge 133.5$\,bits on all TFHE and subring keys). Against an
active server under IND-CPA, we prove that early end-of-sequence termination
creates a 420-request key-recovery oracle, establishing fixed-length execution
as a cryptographic necessity. Finally, we integrate continuous 32-layer zero-shortcut batched 128-token
encrypted prefill (\SI{46.9}{s} end-to-end on one B200---$1.85\times$ faster than
sequential and faster than Perseus's \SI{54.8}{s}) with a single-process
in-VRAM homomorphic KV-cache handoff (\SI{7.07}{ms} device-to-device, zero disk
I/O), completing full joint $128\to 32$ non-interactive generation in
\SI{80.6}{s} with 79/79 (100\%) verbatim BF16 parity across wiki, code, and
chat prompts. Across 698 tie-stress rows and \LargeTokens\ live FP64-audited
tokens under our widened Chebyshev table, \sys records zero argmax glitches
(pure FHE noise $\max\Delta = \LargeFhePolyMaxGap$, purity
$\le \LargeWorstPurity$), matches plaintext BF16 teacher-forced fidelity
(\LargeFheFpPct\% vs.\ \LargeBfFpPct\%), and outperforms plaintext BF16 in
free-running 128-token generation against FP64 (\LargeFrFhePct\% vs.\
\LargeFrBfPct\%, \LargeFrExactPrompts\ vs.\ \LargeFrBfExactPrompts\ verbatim
prompts).
\end{abstract}

\maketitle

\section{Introduction}
\label{sec:intro}

Organizations routinely send contracts, medical records, and proprietary source
code to hosted language models, exposing plaintext prompts and outputs to the
provider. Trusted execution environments narrow that trust to a hardware vendor,
but recent DDR5 memory-bus interposer attacks have broken confidentiality on
current Intel and AMD server platforms~\cite{teefail26,batteringram26}. Fully
homomorphic encryption (FHE)~\cite{gentry09} eliminates the hardware assumption:
an untrusted GPU server computes directly on ciphertexts and learns nothing
beyond public metadata.

For a decade FHE inference on billion-parameter language models was thought to
be impractically slow, but GPU CKKS backends and KV-cached packing have rapidly
closed the gap~\cite{cheddar26,fideslib25,cachemir26,sylph26,odin26,perseus26}.
On Llama-3-8B, Cachemir generates a token in under \SI{100}{s}~\cite{cachemir26},
Sylph in \SI{18}{s} on eight GPUs~\cite{sylph26}, and Perseus in \SI{7.8}{s} on
one GPU~\cite{perseus26}. Belfort's closed-source Bel-0 preview reaches
1.7\tok on eight NVIDIA B200 GPUs using a shared preview secret
key~\cite{bel0}. Crossing one token per second on a \emph{single} GPU with
\emph{per-client} keys and \emph{zero} client round-trips requires solving
three coupled algorithmic and cryptographic problems.

\para{Memory-bound full-ring decoding.} Porting Perseus to a single NVIDIA B200
yields \SI{5.70}{s} per token (\SI{4.92}{s} at context 512). Profiling reveals
that a single decode step executes 4.36 million length-65,536 NTTs and moves
\SI{9.48}{TB} of logical memory traffic: 55.8\% in 214 bootstraps and 39.5\% in
full-ring dense linear projections. Reaching one token per second on one GPU
requires algorithmic redesigns that move batch-1 matrix-vector products out of
the 65,536-degree ring and cut per-token bootstraps by more than $3\times$
without degrading the accuracy of frozen pretrained weights.

\para{Exact token selection and finite-domain safety.} Interactive decoders
return megabytes of encrypted logits to the client at every step so the client
can decrypt, pick the next token, and re-encrypt it. Closing the loop on the
server requires a 128,256-way encrypted argmax whose output feeds straight back
into the encrypted embedding table. Polynomial argmax
circuits~\cite{nexus25,cutmax25} are continuous: on exact or near ties they
produce blended weights, averaging unrelated embedding rows (which differ by
1.04--14.06$\times$ in relative $L_2$ norm) and corrupting the KV cache.
Furthermore, polynomial approximations operate over fixed finite domains: small
evaluations miss rare vocabulary outliers whose standardized logits fall
outside the approximation interval and trigger exponential polynomial blowup.

\para{Output blowup and IND-CPA reaction boundaries.} Returning encrypted
selectors or logits costs 5.0--8.05\,\si{MiB} per generated token, while
naive hybrid CKKS/TFHE integration risks inflating per-client evaluation keys
beyond single-GPU memory. Simultaneously, CKKS and PEGASUS-style CKKS-to-TFHE
switching are IND-CPA secure, not \cpad
secure~\cite{limicciancio21,cheon24exact,santato26}. Any externally visible
client reaction to decrypted tokens---such as terminating a stream upon
decrypting end-of-sequence or aborting on an out-of-range identifier---creates a
key-recovery oracle~\cite{bian26reaction}.

\begin{figure*}[t]
\centering
\begin{tikzpicture}[
  font=\footnotesize,
  box/.style={draw, rounded corners=1.5pt, align=center, inner sep=3.5pt, minimum height=9mm, fill=white},
  host/.style={draw, rounded corners=3pt, inner sep=7pt},
  flow/.style={-{Latex[length=2mm]}, line width=0.65pt},
  lab/.style={font=\scriptsize, align=center, inner sep=1.5pt}]
\node[box, fill=black!7, text width=33mm] (kg) {OS-random keygen\\$s$ ($a=b$), $\slwe$, $s_{\mathrm{br}}$};
\node[box, below=5mm of kg, text width=33mm] (enc) {1-shot prompt encrypt\\seeded 5-row selectors};
\node[box, below=5mm of enc, text width=33mm] (dec) {compact LWE decrypt\\17 bits/tok (\SI{0.65}{ms})};
\begin{scope}[on background layer]
\node[host, fit=(kg)(enc)(dec), fill=black!2.5,
      label={[font=\footnotesize\bfseries, anchor=south west, inner sep=2pt]north west:Trusted CPU Client (all secrets)}] (client) {};
\end{scope}
\node[box, right=56mm of kg, yshift=-2.5mm, text width=33mm] (emb) {encrypted 128K\\embedding lookup};
\node[box, right=8mm of emb, fill=blue!6, text width=35mm] (dec32) {32-layer FHE decoder\\$\Ring{N}\!\to\!\Ring{D}$ + 66 lifts (\SI{676}{ms})};
\node[box, below=11mm of dec32, fill=black!10, text width=35mm] (arg) {tie-safe 128K argmax\\28.6K CUDA graph (\SI{269}{ms})};
\node[box, below=11mm of emb, text width=33mm] (out) {compact output buffer\\17 $\slwe$ bits/tok (\SI{57.2}{kB})};
\begin{scope}[on background layer]
\node[host, fit=(emb)(dec32)(arg)(out), minimum height=38.5mm, fill=black!2.5,
      label={[font=\footnotesize\bfseries, anchor=south west, inner sep=2pt]north west:Untrusted GPU Server (1$\times$ B200, public keys only)}] (server) {};
\end{scope}
\draw[flow] (emb) -- (dec32);
\draw[flow] (dec32) -- node[lab, right, xshift=1pt] {2 logit\\pages} (arg);
\draw[flow] (arg) -- node[lab, above=1pt] {17 bits} (out);
\draw[flow] (arg.north) -- ++(0,4.2mm) -| node[lab, pos=0.25, above=0.5pt] {crisp one-hot (closed loop)} (emb.south);
\draw[flow, dashed] (client.east |- kg) -- node[lab, above=1.5pt] {\textcircled{\scriptsize 1} public evaluation keys, once (\SI{7.70}{GB})} (server.west |- kg);
\draw[flow] (client.east |- enc) -- node[lab, above=1.5pt] {\textcircled{\scriptsize 2} encrypted prompt, one shot (\SI{2.50}{MiB}/tok)} (server.west |- enc);
\draw[flow] (server.west |- dec) -- node[lab, above=1.5pt] {\textcircled{\scriptsize 3} compact encrypted token IDs (\SI{57.2}{kB}/tok)} (client.east |- dec);
\node[lab, below=1.5pt] at ($(client.east |- dec)!0.5!(server.west |- dec)$) {0 client round-trips during generation};
\end{tikzpicture}
\caption{\sys separated client--server architecture on a single NVIDIA B200.
All secret keys stay on the trusted CPU client. After a one-time \SI{7.70}{GB}
public key setup and one-shot encrypted prompt upload, the GPU server runs all
32 layers, tie-safe 128,256-way argmax, and encrypted embedding lookup in a
closed loop with zero client round-trips, returning 17 compact binary LWE
ciphertexts per generated token.}
\label{fig:arch}
\end{figure*}
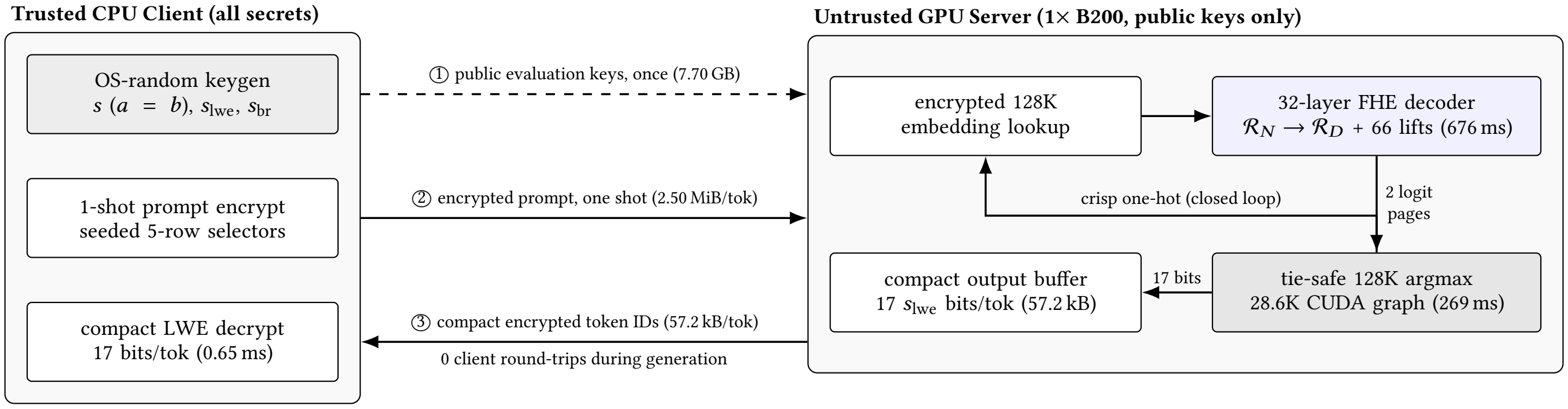

\para{Contributions.} We present \sys (Figure~\ref{fig:arch}), the first
single-GPU, zero-round FHE inference engine to exceed 1\tok on frozen,
unmodified Llama-3.1-8B-Instruct~\cite{llama3} with per-client keys and 128-bit
security. Every result in this paper is measured directly on live NVIDIA B200
hardware. We make four contributions:

\begin{itemize}
\item \textbf{Algorithmic decoder acceleration to \SI{676.3}{ms/tok}}
  (\S\ref{sec:decoder}). Guided by a B200 memory-traffic audit (\SI{9.48}{TB}
  logical traffic, 214 bootstraps), we factor batch-1 dense projections into a
  $16\times$ smaller subring ($D=4{,}096$, $d_{\mathrm{num}}=2$) with
  late-conjugation BSGS and signed-orbit parity-zeroing, cutting dense
  projections $25.2\times$ to under 4\% of layer cost with zero full-ring
  rotations. Combined with a $214\to 66$-lift schedule and complex-doubled
  8-stage attention, interactive decoding drops $7.0\times$ from \SI{4.92}{s}
  to \SI{0.705}{s} while preserving plaintext BF16 fidelity.
\item \textbf{Tie-safe hybrid 128,256-way argmax and compact output}
  (\S\ref{sec:argmax}--\S\ref{sec:compact}). CKKS concentrates logits via
  coefficient-0 global sums and power squaring; a short sequence of TFHE
  programmable bootstraps then executes a $32^3\times 4$ discrete descent and
  quarter tournament, producing a crisp one-hot selector
  (purity $\le \LargeWorstPurity$) even on 16-way exact ties. Resident lifts
  ($12\to 8$), direct single-PBS normalization, $k_\ell=2$ multi-LUT PBS, and a
  28,643-node CUDA graph bring argmax from \SI{472.1}{ms} to \SI{268.9}{ms},
  reaching \SI{945.65}{ms/tok} (1.057\tok) end-to-end. Linearly aggregating the
  Stage-E indicators emits 17 binary LWE ciphertexts (\SI{57.2}{kB/tok},
  $146.2\times$ smaller than audited transcripts) with zero new keys.
\item \textbf{Finite-domain safety audit across \LargeTokens\ live tokens and
  32-layer batched prefill} (\S\ref{sec:fidelity}--\S\ref{sec:prefill32}).
  Scaling live FP64 evaluation to \DefTokens\ tokens uncovered deterministic
  Chebyshev tail overflow on Llama-3.1's glitch token 82000 ($z=-18.13$).
  Widening the startup polynomial interval ($z\in[-30.0,+31.6]$) eliminates it
  at zero latency or VRAM cost: a complete \LargeTokens-token live B200 sweep
  (200 prompts $\times$ 128 tokens) records zero glitches (pure FHE vs.\
  \code{poly} $\max\Delta=\LargeFhePolyMaxGap$), 100\% compact LWE exactness,
  and outperforms plaintext BF16 in free-running FP64 parity
  (\LargeFrFhePct\% vs.\ \LargeFrBfPct\%). We further integrate continuous
  32-layer zero-shortcut batched 128-token encrypted prefill (\SI{46.9}{s}
  end-to-end, \SI{143.7}{GiB} VRAM---faster than Perseus's \SI{54.8}{s}) with a
  single-process in-VRAM homomorphic KV-cache handoff (\SI{7.07}{ms} D2D, zero
  disk I/O) directly into \sys's non-interactive decoder (\SI{80.6}{s} full
  joint $128\to 32$, 79/79 verbatim BF16 parity).
\item \textbf{128-bit security audit and reaction-oracle analysis}
  (\S\ref{sec:security}). Every active evaluation key clears 128-bit security
  under the Homomorphic Encryption Standard / \code{BDGL16} sieving model
  ($\ge 129.3$\,bits) and $\ge 133.5$\,bits under \code{MATZOV} across all TFHE
  and subring keys (including upgrading subring keys from $d_{\mathrm{num}}=1$
  to $d_{\mathrm{num}}=2$ to clear \code{MATZOV}). Against an active server, we
  prove that stopping early upon decrypting end-of-sequence yields a
  420-request key-recovery oracle, establishing fixed-length generation as a
  cryptographic requirement under IND-CPA.
\end{itemize}

\section{Background}
\label{sec:background}

\subsection{CKKS, TFHE, and Scheme Switching}

\para{RNS-CKKS.} CKKS~\cite{ckks17} encrypts a vector of $S=N/2$ complex
numbers in the cyclotomic ring $\Ring{N}=\mathbb{Z}[X]/(X^N+1)$ and supports
slot-wise addition, multiplication, and cyclic Galois rotations. Each
multiplication adds small approximation error and consumes one prime modulus
level; residue-number-system (RNS) representations keep all arithmetic in
machine words for GPU execution~\cite{rnsckks18,jung21,cheddar26,fideslib25}.
When levels are exhausted, \emph{bootstrapping}~\cite{ckksboot18,bossuat21}
restores them and typically dominates deep circuits. We build on Perseus's
32-bit GPU-native chain \code{n32sph}~\cite{perseus26}: $N=65{,}536$, 51 base
primes ($\log_2 Q=1{,}370.3$), 13 auxiliary key-switching primes
($\log_2 P=359.1$, $d_{\mathrm{num}}=4$, total $\log_2(QP)=1{,}730.0$),
Slot-to-Coefficient-first (StC-first) bootstrapping with sparse-secret
encapsulation ($h=32$ bottom secret, wide-error shift $t=181$)~\cite{bossuat22},
and in-kernel ChaCha12 regeneration of key-switching masks~\cite{perseus26}.

\para{TFHE programmable bootstrapping.} TFHE~\cite{tfhe20} and
FHEW~\cite{fhew15} encrypt scalar values in LWE ciphertexts. Programmable
bootstrapping (PBS)~\cite{pbs21} simultaneously refreshes noise and evaluates a
negacyclic lookup table $f:[-1,1)\to\mathbb{R}$ via blind rotation over a GLWE
ring (degree $n_{\mathrm{br}}=2{,}048$, two-prime modulus
$q_{\mathrm{br}}\approx 2^{52}$). Multi-bit blind rotation groups binary LWE
key bits to cut NTTs $4\text{--}5\times$, and multi-LUT PBS ($k_\ell=2$)
evaluates two independent tables on the same LWE input in one blind
rotation~\cite{multivalue19,manylut21}. Native chaining key-switches a PBS
output directly back to an LWE ciphertext mod $p_0$ without leaving TFHE.

\para{Scheme switching.} CHIMERA~\cite{chimera20} and
PEGASUS~\cite{pegasus21} bridge CKKS and TFHE: a CKKS coefficient at the bottom
prime $p_0\approx 2^{28}$ is ring-switched to a smaller subring
($n_{\mathrm{sub}}=2{,}048$), sample-extracted, and key-switched to a binary
LWE ciphertext ($n_{\mathrm{lwe}}=840$); after PBS, outputs are arcsine-warped
and repacked back into CKKS slots, where the sine evaluation of CKKS
bootstrapping unwarps them. \sys invokes this bridge only on scalars and a few
dozen discrete decision values per token, never on the 128,256 logits.

\subsection{Autoregressive Decoding}

A decoder-only transformer~\cite{vaswani17} maps a token sequence to a logit
vector over vocabulary $V$. Greedy decoding appends the argmax token and
repeats, caching per-layer attention keys and values (the KV cache) so each
decode step runs one forward pass. Llama-3.1-8B-Instruct~\cite{llama3} has 32
layers, hidden size $d=4{,}096$, SwiGLU intermediate size $14{,}336$, 32 query
heads with 8 grouped KV heads, and $V=128{,}256$.

We call encrypted generation \emph{interactive} if the client decrypts logits
and re-encrypts the next token at every step, and \emph{non-interactive} if the
client uploads the prompt once and receives the generated answer with zero
round-trips during generation. Non-interactive \emph{inference} was established
for single forward passes~\cite{nexus25}; non-interactive \emph{generation}
additionally requires the server to compute an exact next-token selector and
feed it back into the encrypted embedding lookup.

\subsection{IND-CPA, \cpad, and Reaction Attacks}
\label{sec:bg-cpad}

Because practical FHE schemes are malleable, chosen-ciphertext security is
unavailable and deployments target IND-CPA: ciphertexts hide plaintexts as long
as the adversary never observes decryptions. Li and
Micciancio~\cite{limicciancio21} showed that CKKS breaks once decrypted
approximate outputs are exposed, motivating \cpad security. Subsequent attacks
extended key recovery to exact schemes with non-negligible evaluation
error~\cite{cheon24exact,checri24} and to PEGASUS-style
CKKS$\leftrightarrow$TFHE switching, where Santato and
Zanotto~\cite{santato26} recover the CKKS secret key through exact TFHE
decryption queries unless ciphertext hygiene and noise flooding~\cite{lmss22}
are enforced (and under-calibrated flooding has itself been
broken~\cite{guo24}).

Crucially, an adversary need not see raw decrypted values to mount key
recovery. In a \emph{reaction attack}~\cite{hall99,bleichenbacher98,vaudenay02},
observing even a single bit of client behaviour---an early hang-up, abort, or
retry---suffices to recover TFHE~\cite{chaturvedi24} and
CKKS~\cite{bian26reaction} keys. IND-CPA therefore protects an FHE inference
deployment only when the client's externally visible behaviour is independent
of every decrypted value (\S\ref{sec:security}).

\section{Protocol and Threat Model}
\label{sec:overview}

Figure~\ref{fig:arch} shows the four-phase protocol between two strictly
separated processes (or hosts). \textbf{(1) One-time setup:} The trusted CPU
client generates fresh OS-random secrets $(s, s_{\mathrm{sub}}, \slwe,
s_{\mathrm{br}})$ and exports \SI{7.70}{GB} of public evaluation keys; the GPU
server validates key hashes, builds device plans, precomputes the public
position-0 BOS state, and freezes its \SI{178.34}{GiB} CUDA arena.
\textbf{(2) One-shot prompt upload:} Given private prompt tokens
$(t_1,\dots,t_p)$ and requested generation length $g$ ($1+p+g\le 512$), the
client encrypts all $p$ one-hot selectors and sends $(p,g)$ plus the ciphertexts
in one message (\SI{2.50}{MiB} per prompt token). \textbf{(3) Autonomous GPU
execution (0 client rounds):} The server runs $p-1$ sequential prefill steps
updating the encrypted KV cache, followed by $g$ autonomous decode steps that
each run all 32 layers, replay the tie-safe 128,256-way argmax CUDA graph, feed
the resulting crisp one-hot selector directly into the next embedding lookup,
and buffer 17 compact $\slwe$ output bits. \textbf{(4) One-shot compact return:}
The server transmits all $g\times 17$ binary LWE ciphertexts
(\SI{57.2}{kB/tok}), which the client decrypts on CPU in under \SI{1}{ms/tok}
and truncates locally at end-of-sequence.

\subsection{Threat Model}

\para{Parties.} The client process/host is trusted: it generates and holds all
secret keys and sees plaintext prompts and outputs. The GPU server---including
its memory, disks, and operator---is untrusted for confidentiality. Model weights
are public frozen Llama-3.1-8B-Instruct weights used in the clear.

\para{Adversaries.} We consider two adversaries. \textbf{A1} (the \emph{passive
server}) executes the protocol faithfully while recording all public keys,
ciphertexts, intermediate states, and timing. \textbf{A2} (the \emph{active
server}) may additionally substitute arbitrary ciphertexts, craft malformed
replies, and observe client reactions such as early connection termination or
re-keying.

\para{Goals.} \textbf{G1 (confidentiality):} A1 learns nothing about private
prompts, intermediate activations, or generated tokens beyond the declared
metadata below. \textbf{G2 (reaction-free client behaviour):} No externally
observable client behaviour depends on decrypted values during a session,
allowing G1 to rest on IND-CPA (\S\ref{sec:bg-cpad}); any residual dependence
is bounded explicitly against A2.

\para{Declared metadata and public BOS.} The server observes prompt length $p$,
requested generation length $g$, evaluation-key sizes, and timing. Position~0
holds Llama-3.1's fixed public start-of-sequence token (\code{128000}), whose
layer-0 state is data-independent and precomputed at startup; all $p$ private
prompt tokens and all $g$ generated tokens execute entirely under FHE. Clients
needing length hiding must pad prompts and fix $g$ locally.

\para{Non-goals.} \sys does not provide computational integrity or verifiable
FHE~\cite{viand23,manulis24}: A2 can return ciphertexts that decrypt to wrong
tokens, and the client cannot verify correct evaluation. We do not defend a
compromised client host or hide traffic existence.

\subsection{Design Requirements}

\noindent\textbf{R1 (sub-second, zero-round generation).} Decode must overcome
memory-bound full-ring arithmetic and close the autoregressive loop with an
exact, tie-safe, finite-domain-safe server-side selector (\S\ref{sec:engine}).

\noindent\textbf{R2 (strict key separation and compactness).} Secret keys are
generated freshly per client from OS entropy and never touch the GPU server;
public keys and output wire traffic must fit single-GPU budgets
(\S\ref{sec:keys}).

\noindent\textbf{R3 (content-oblivious execution).} Ciphertext sizes, step
counts, CUDA-graph execution, and client-side control flow must depend solely
on public parameters $(p,g)$ (\S\ref{sec:security}).

\section{The \sys Engine}
\label{sec:engine}

The \sys engine consists of a GPU server binary and a separated CPU client
binary built atop Perseus~\cite{perseus26}. Crossing one token per second on a
single NVIDIA B200 without client round-trips requires solving two algorithmic
problems: collapsing the memory traffic of the 32-layer transformer decoder
(\S\ref{sec:decoder}) and replacing interactive logit decryption with a fast,
tie-safe encrypted 128,256-way argmax and compact output wire
(\S\ref{sec:argmax}--\S\ref{sec:compact}). Table~\ref{tab:algo-summary}
summarizes how each algorithmic change reduces operation counts and latency.

\begin{figure*}[t]
\centering
\begin{tikzpicture}[
  font=\footnotesize,
  box/.style={draw, rounded corners=1.5pt, align=center, inner sep=2.5pt, minimum height=8.5mm, text width=27.5mm, fill=white},
  sub/.style={box, fill=blue!6},
  pbs/.style={box, fill=black!12},
  flow/.style={-{Latex[length=2mm]}, line width=0.6pt},
  lab/.style={font=\scriptsize, align=center, inner sep=1pt}]
\node[box] (sel) {token selector\\one-hot, 2 CKKS pages};
\node[box, right=6.5mm of sel] (emb) {embedding lookup\\(unified key $a=b$)};
\node[sub, right=6.5mm of emb, text width=31mm] (dec) {32-layer FHE decoder\\$\Ring{N}\!\to\!\Ring{D}$ subring + 66 lifts};
\node[box, right=6.5mm of dec] (head) {output head\\128,256 logits};
\node[box, below=10.5mm of head] (A) {\textbf{A} lift, scale $\tfrac{1}{64}$\\4 real registers};
\node[pbs, left=6.5mm of A] (B) {\textbf{B} standardize\\coeff-0 $\mu,\sigma$ by PBS};
\node[box, left=6.5mm of B] (C) {\textbf{C} concentrate\\Chebyshev $\softplus^2$};
\node[pbs, left=6.5mm of C] (D) {\textbf{D} amplify\\10 norm.\ squarings};
\node[pbs, below=8.5mm of D, text width=33mm] (E) {\textbf{E} discrete descent\\$3\times 32$-way + 4-way};
\node[box, right=6.5mm of E, text width=30mm] (out) {17 binary $\slwe$ bits\\(\SI{57.2}{kB}/tok to client)};
\draw[flow] (sel) -- (emb);
\draw[flow] (emb) -- (dec);
\draw[flow] (dec) -- (head);
\draw[flow] (head) -- (A);
\draw[flow] (A) -- (B);
\draw[flow] (B) -- (C);
\draw[flow] (C) -- (D);
\draw[flow] (D) -- (E);
\draw[flow] (E) -- (out);
\draw[flow] (E.west) -- ++(-8mm,0) |- node[lab, pos=0.25, left] {exact one-hot\\for next step} (sel.west);
\draw[flow] ($(sel.north)+(0,4.5mm)$) -- node[lab, right, pos=0.25] {one-shot encrypted prompt} (sel.north);
\node[lab, anchor=west] at ($(out.east)+(5mm,2.5mm)$) {\tikz{\node[draw, fill=blue!6, minimum width=3mm, minimum height=2.5mm, inner sep=0pt] {};} subring $\Ring{4096}$ linear projections};
\node[lab, anchor=west] at ($(out.east)+(5mm,-2.5mm)$) {\tikz{\node[draw, fill=black!12, minimum width=3mm, minimum height=2.5mm, inner sep=0pt] {};} uses TFHE programmable bootstraps};
\end{tikzpicture}
\caption{One non-interactive decode step (\SI{945.65}{ms} steady-state on one
B200). Top row: embedding lookup, 32-layer subring-factored 66-lift decoder,
and vocabulary head (\SI{676.3}{ms}). Stages A--E: tie-safe hybrid CKKS/TFHE
argmax captured as one 28,643-node CUDA graph (\SI{268.9}{ms}), feeding an
exact encrypted one-hot selector into the next step and emitting 17 binary LWE
token-ID bits.}
\label{fig:step}
\end{figure*}
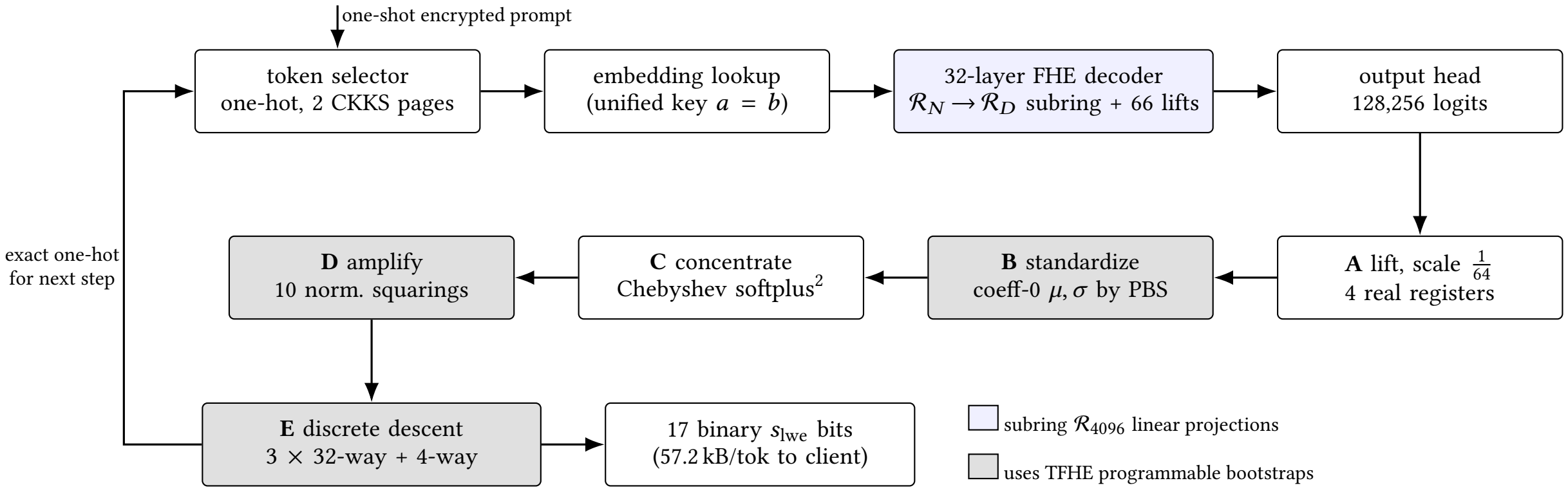

\subsection{Traffic Diagnosis and Decoder Redesign}
\label{sec:decoder}

\para{Hardware traffic diagnosis.} On an NVIDIA B200 (\SI{191.5}{GB} HBM3e,
\SI{7.05}{TB/s} measured STREAM triad bandwidth), our initial port of Perseus
took \SI{5.70}{s} per token with packed keys (\SI{4.92}{s} at context 512 with
dense keys). Exact host-scheduler replay over one decode step recorded
4,363,858 length-65,536 single-prime NTTs and \SI{9.48}{TB} of modeled logical
read/write traffic. Two components accounted for 95.2\% of all traffic:
\emph{bootstrapping} consumed 55.8\% (\SI{5.28}{TB} across 214 bootstraps per
token, with sine evaluation alone emitting 1.13M NTTs), and \emph{full-ring
linear projections plus key switching} consumed 39.5\% (\SI{3.74}{TB}, evaluating
baby-step giant-step matrix products inside $\Ring{N}$ over 1.57M weight rows).
Crossing 1\tok on one GPU therefore required moving batch-1 linear projections
out of $\Ring{N}$ and cutting bootstraps by more than $3\times$.

\para{Subring-factored real-linear projections ($\Ring{N}\to\Ring{D}$).}
Standard diagonal BSGS~\cite{hs14} and encoder matrix schemes~\cite{thor25,moai25,nexus25}
perform $\mathcal{O}(\sqrt{d})$ automorphisms inside $\Ring{N}$ ($N=65{,}536$).
During batch-1 autoregressive decoding, however, activation vectors have period
$bD \ll N$ ($d=4{,}096$ or SwiGLU intermediate $14{,}336$). Building on
cyclotomic field switching~\cite{ghps12} and MLWE ring packing~\cite{hermes23},
we factor all batch-1 dense projections (\code{QKV}, \code{O}, \code{Gate+Up},
and \code{Down}) through a $16\times$ smaller evaluation subring
$\Ring{D}=\mathbb{Z}[Y]/(Y^D+1)$ with $D=4{,}096$, $Y=X^{16}$, $T=N/D=16$, two
26-bit primes $Q_{\mathrm{sub}}=q_A q_B$ (51.9\,bits), and a 2-digit
($d_{\mathrm{num}}=2$) auxiliary prime $P_{\mathrm{sub}}=p_U$ (28.0\,bits,
total 79.9\,bits, giving 174.6\,bits under \code{MATZOV}; \S\ref{sec:params}).

Multiplying a periodic real parent ciphertext by a public $(1\pm i)$ mask folds
each period-$bD$ vector into $b$ complex subring sections. Writing
$a(X)=\sum_{j=0}^{T-1} a_j(Y) X^j$ and the parent secret
$s(X)=\sum_{j=0}^{T-1} s_j(Y) X^j$, each residue section $r$ obeys the exact
negacyclic convolution
\begin{equation}
  [a\cdot s]_r \;=\; \sum_{j=0}^{T-1} a_j(Y)\cdot Y^{\mathbf{1}[j>r]}\, s_{(r-j)\bmod T}(Y)
  \quad \text{in }\Ring{D}.
\end{equation}
Precomputed client switching keys (\SI{46.1}{MB} total) transition directly
into $\Ring{D}$ with \emph{zero $N=65{,}536$ rotations} and zero client-side
weight preprocessing.

Inside $\Ring{D}$, any real-linear map $y=Wx$ decomposes in complex slots
$z_k\in\mathbb{C}^{D/2}$ into $\mathbb{C}$-linear and conjugate-linear
diagonals with frozen weights $W$ and RMSNorm gains $\gamma$ folded offline.
Two algebraic techniques make this numerically lossless and memory-compact:
\begin{enumerate}
\item \emph{Late-conjugation BSGS:} Grouping both Galois signs
  ($\sigma_{5^{Bm}}$ and $\sigma_{-5^{Bm}}$) into the giant-step loop ensures
  ordinary and conjugated branches experience identical baby-step key-switching
  noise, eliminating a $47\times$ chart error blowup on the \code{Down}
  projection ($24.9\% \to 0.53\%$ RMS, further tuned to $0.02\%\text{--}0.13\%$)
  while amortizing modulus down-scaling once per output shard.
\item \emph{Signed-orbit parity-zeroing ($u_0$-elimination):} Synthesizing
  $2g$ real output tiles from $g$ complex shards over $2g$-th roots $\xi_h$
  encounters an end-chart singularity at $u_0$, where
  $\min|\operatorname{Im}(\xi_0^g)| \approx 3.83\times 10^{-4}$ amplifies
  weights by roughly $2{,}600\times$. For the $4{,}096\to 28{,}672$
  \code{Gate+Up} projection ($g=8$, 16 tiles of length 2,048), placing the 14
  live tiles at indices $\{0..6,9..15\}$ and setting the two spare tiles to
  exact negative parity sums
  \begin{equation}
    t_7 = -\!\!\!\sum_{m\in\{1,3,5,9,11,13,15\}}\!\!\! t_m, \qquad
    t_8 = -\!\!\!\sum_{m\in\{0,2,4,6,10,12,14\}}\!\!\! t_m
  \end{equation}
  forces both the ordinary average and alternating average identically to zero,
  vanishing $u_0\equiv 0$. All 28,672 outputs pack into exactly 7 complex
  shards with well-conditioned 16-bit diagonals and zero weight duplication.
\end{enumerate}
Factorizing the $D=4{,}096=16^3$ NTT into three shared-memory radix-16 stages
and striping sixteen 26-bit weight residues into thirteen 32-bit words cuts
resident weight storage from 56 to \SI{45.5}{GiB} and speeds up MLP dense
projections $25.2\times$ (\SI{27.94}{ms} $\to$ \SI{1.11}{ms/layer}). Across the
integrated 32-layer decoder, linear projections fall below 4\% of layer cost.

\para{Bootstrap collapse ($214\to 66$ lifts) and 8-stage attention.}
With linear layers compressed, bootstrapping and attention nonlinearities
dominate. We restructure the 32-layer schedule from 214 bootstraps down to
\emph{66 real lifts per token}---two lifts per interior layer (31 \code{QKV}
lifts plus 31 shorter raise-drop-5 \code{Gate+Up} lifts landing at limb 18)
and four edge lifts at layers 0, 31, and the output head. Each attention block
shares two query fields across 16 key and 32 value cache pages (\SI{19.94}{GB}
for context 512), evaluates the centered softmax numerator as a single complex
degree-31 polynomial followed by squaring and real-part extraction
$2\operatorname{Re}(Z^2)$ (effective degree 62 at half the multiplications),
computes the softmax reciprocal using bucketed sequence lengths rounded to
multiples of 64, and prescales cached values at write time to eliminate all 32
value-read rescales per layer. Interior RMSNorm evaluates degree-15 inverse
square root in 7 relinearizations at depth 4, paired with degree-30 even
SwiGLU.

An important fidelity trade-off emerged during optimization: truncating the
attention reciprocal from 8 stages to 7 stages on layers 5--31 saves only
\SI{23.5}{ms/tok} (\SI{676.3}{ms} $\to$ \SI{652.8}{ms}), yet triples KL
divergence on 511-token WikiText ($0.0037 \to 0.0110$) and inflates
non-interactive BF16 KL divergence $4.4\text{--}5.5\times$ (dropping
free-running agreement on 96 test tokens from 94.8\% to 59.4\%). Our production
engine therefore retains full 8-stage attention across all 31 interior layers
(\SI{676.3}{ms/tok}), achieving cleartext polynomial benchmarks of 9.582
WikiText-2 perplexity, 82.15\% ARC-Easy, 53.75\% ARC-Challenge, 73.64\%
WinoGrande, and 79.56\% HellaSwag with zero non-finite values.

\subsection{Tie-Safe Hybrid 128,256-Way Argmax}
\label{sec:argmax}

\para{Why selection must be exact.} In non-interactive generation, two complex
CKKS pages carry the 128,256 logits (with the remaining 2,816 slots padded),
and the selected token's two-page one-hot \emph{selector} feeds directly back
into the linear embedding lookup $h_0=E^\top e$ (Figure~\ref{fig:step}).
Polynomial argmax circuits~\cite{cheoncompare20,phoenix22,nexus25,cutmax25} are
continuous functions: when two logits tie, both receive weight $0.5$, yielding
the average of two unrelated embedding rows. Across real near-tie pairs
($\text{gap}<0.25$) in Llama-3.1-8B-Instruct, relative $L_2$ embedding distances
span $1.04\text{--}14.06\times$ (median $1.26\times$). Exact and near ties are
routine: 8 of 423 real BF16 logit vectors have exact $0.0$ ties, 7 of 122 FP32
vectors have gaps $\le 0.05$ (minimum $0.0117$), and CKKS logits carry
$\approx 0.05$ RMS noise. The selector must therefore resolve every input---even
a 16-way exact tie---to a single crisp index.

\para{Five-stage hybrid CKKS/TFHE argmax.} We let CKKS execute wide parallel
arithmetic over all 128,256 slots and delegate every scalar normalizer and
discrete tie-break to TFHE PBS. Crucially, every CKKS global sum avoids
$\mathcal{O}(\log N)$ rotation trees by multiplying by a constant-one (or mask)
plaintext and extracting coefficient~0 directly into a single LWE ciphertext.

\emph{Stage A (lift and split):} The two logit pages are rescaled by $1/64$,
bootstrapped, and split into four real 32,768-slot registers $X_0,\dots,X_3$,
with the 2,816 padding slots shifted down by $u_{\mathrm{pad}}=-0.3$
($-19.2$ logits).

\emph{Stage B (standardize):} Two coefficient-0 extractions compute the global
mean $\mu$ and variance $\sigma^2$; two scalar PBS lookups return $\mu$ and
the normalized inverse standard deviation, mapping logits to standardized
scores $z_i=(x_i-\mu)/\sigma$ and affine Chebyshev argument $\tau_i$.

\emph{Stage C (concentrate):} A degree-19 Chebyshev polynomial evaluated via
Paterson--Stockmeyer baby/giant steps applies $\softplus((z-3)/22)^2$,
suppressing the vocabulary bulk while retaining top candidates.

\emph{Stage D (amplify):} Ten rounds of $X_q \leftarrow (c\cdot X_q)^2$ sharpen
the distribution, as in power-softmax~\cite{powersoftmax24,cutmax25}. Each
round extracts $S_2=\sum_{q,j} X_{q,j}^2$ via coefficient~0. Rounds 0--4 use a
wide-range 18-threshold window count ($k\in\{0,\dots,18\}$, discrete levels
spaced $0.10$ apart) followed by a $k_\ell=2$ multi-LUT PBS to select a power
of $\sqrt{2}$. Once five rounds confine $S_2\in[0.013,0.64]$ (covering 16-way
ties through unique winners), rounds 5--9 switch to a single direct PBS
computing $\sqrt{0.78/S_2}$ (clamped to $[0.5,7.5]$).

\emph{Stage E (discrete $32^3\times 4$ descent and quarter tournament):}
Stages A--D still blend ties; Stage~E breaks them deterministically. Factor a
slot index as $(q,c_0,c_1,c_2)$ with quarter $q\in\{0..3\}$ and three 5-bit
digits $c_\ell\in\{0..31\}$. Collapsing quarters into $v=\sum_q X_q$, for each
digit $\ell\in\{0,1,2\}$ the engine extracts 32 class masses $m_0,\dots,m_{31}$
via a single masked coefficient-0 multiplication, evaluates one $k_\ell=2$
multi-LUT PBS per class to obtain binary active ($f_c=[m_c\ge 0.06]$) and
dominant ($g_c=[m_c\ge 0.85]$) flags, and computes a linear prefix-priority
score
\begin{equation}
  \mathrm{score}_c = 12\,g_c + f_c - w_c - E_c - 6\sum_{j=0}^{31} g_j - \tfrac{1}{2},
\end{equation}
where $w_c$ and $E_c$ are exclusive prefix-any flags within and across groups
of 8 classes. A threshold PBS yields a unique one-hot native LWE indicator
$h_0^{(\ell)},\dots,h_{31}^{(\ell)}$ choosing the dominant class if one exists,
else the first active class in index order. Repacking $h^{(\ell)}$ into a CKKS
mask, polishing twice with $t\mapsto t^2(3-2t)$, and masking $v$ narrows the
survivors to one slot index across up to four quarters. A batched 6-way
pairwise PBS tournament on the four masked quarter masses produces one-hot
quarter indicators $u_0,\dots,u_3$; repacking $e_q=u_q\cdot W$ at limb 4 closes
the loop for the next step.

\para{Lossless argmax acceleration (\SI{472.1}{ms} $\to$ \SI{268.9}{ms}).}
Four algorithmic and systems optimizations cut argmax latency $1.76\times$
without altering mathematical fidelity: (1) replacing generic lifts with the
decoder's resident bootstrapping tables (using a dedicated spare buffer to
avoid graph aliasing) cuts real argmax lifts from 12 to 8; (2) direct
single-PBS normalization in rounds 5--9 replaces four PBS calls and a rotation
per round with one lookup and skips Stage-E's first renormalization;
(3) $k_\ell=2$ multi-LUT interleaved PBS halves 64 class lookups to 32 per
level, removing 8 PBS passes per token; and (4) capturing the entire integrated
argmax---every CKKS op, lift, TFHE switch, PBS, and output key-switch---into a
single \emph{28,643-node CUDA graph} removes launch overhead and guarantees
data-independent execution time.

\subsection{Compact Output, Unified Keying, and Speedup Summary}
\label{sec:compact}
\label{sec:keys}

\para{Zero-key-overhead compact 17-bit output.} Returning encrypted selectors
costs \SI{5.00}{MiB/tok} (\SI{8.05}{MiB/tok} with audited logits). Because
Stage~E already holds exact native one-hot LWE indicators $h_c^{(\ell)}$ and
$u_q$, the server homomorphically sums them into 17 binary token-ID bits,
\begin{equation}
  \mathsf{bit}_{5\ell+b} = \!\!\sum_{c:(c\gg b)\& 1=1}\!\! h_c^{(\ell)},
  \quad \mathsf{bit}_{15}=u_1+u_3,
  \quad \mathsf{bit}_{16}=u_2+u_3,
\end{equation}
and key-switches all 17 ciphertexts via the \emph{existing} TFHE chain key
($s_{\mathrm{br}}\to\slwe$) inside the argmax CUDA graph. Output size drops
$146.2\times$ to $17\times 841\times 4 = 57{,}188$\,bytes per token
(\SI{1.75}{MiB} for 32 tokens) with zero new evaluation keys. The client
decrypts in \SI{0.65}{ms/tok} via 17 inner products mod $p_0$, applies
$\unwarp(\cdot,3)$, thresholds at $0.5$, and inverts the StC bit-reversal
bijection $\mathrm{slot}=(\operatorname{rev}_{15}(k)+1)\bmod 32{,}768$ to
recover $\mathrm{tok}=32{,}768\,q+\mathrm{slot}$.

\para{Unified client keying (\SI{7.70}{GB}).} The client generates all secrets
from OS entropy (using a local client-side helper during startup to synthesize
subring switching keys) and exports only public evaluation keys
(Table~\ref{tab:keys}); the server binary links a non-functional decryption
stub. Unifying the embedding-lookup and decoder CKKS secrets ($a=b$) eliminates
any $b\to a$ switching key, and auditing the argmax rotation set confirms all
48 argmax rotations are a strict subset of the decoder's 71 rotation keys
(adding zero CKKS rotation keys). Prompt tokens are encrypted on CPU via
precomputed unit basis elements and NTT-domain Galois lane permutations over
seeded blank pages (\SI{2.50}{MiB} per token), enforcing a single-BOS
invariant (omitting the public leading BOS token prevents abnormal early-layer
activation norms).

\begin{table}[t]
\caption{Algorithmic speedup attribution on one NVIDIA B200 for frozen
Llama-3.1-8B-Instruct (context 512).}
\label{tab:algo-summary}
\small
\setlength{\tabcolsep}{3.0pt}
\begin{tabular}{@{}>{\raggedright\arraybackslash}p{0.39\columnwidth}>{\raggedright\arraybackslash}p{0.36\columnwidth}r@{}}
\toprule
Algorithmic change & Complexity / op reduction & Latency \\
\midrule
B200 Perseus baseline & 214 lifts, 4.36M NTTs, 9.48\,TB & \SI{4919}{ms} \\
Cached weights, seeded entry & Eliminates online weight transforms & \SI{2870}{ms} \\
Subring $\Ring{N}\!\to\!\Ring{D}$ + $u_0$-elim. & 0 full-ring rots in MLP/QKV ($25.2\times$) & \SI{1363}{ms} \\
66-lift collapse + floor-64 attn & $214\!\to\!66$ lifts; deg-62 doubling & \SI{705}{ms} \\
\midrule
+ Hybrid 128K argmax (v1) & 0 client rounds; 12 lifts, 472\,ms & \SI{1128}{ms} \\
+ 8-stage, resident lifts, $\mathsf{tv}_{13}$ & $12\!\to\!8$ argmax lifts; 57\,kB wire & \SI{975}{ms} \\
+ $k_\ell\!=\!2$ MLUT + 28.6K graph & $-8$ PBS passes; 268.9\,ms argmax & \textbf{\SI{946}{ms}} \\
\bottomrule
\end{tabular}
\end{table}

\begin{table}[t]
\caption{Public evaluation keys of one client (\SI{7.70}{GB} total, generated
in \SI{13.97}{s} on 12 CPU threads; zero extra CKKS rotations for argmax).}
\label{tab:keys}
\small
\begin{tabular}{@{}lr@{}}
\toprule
Key material & Size (MB) \\
\midrule
CKKS main set (71 rots, relin, conj, sparse encaps) & 4,348.1 \\
Direct first-stage bootstrapping rotation table & 2,566.9 \\
Embedding lookup (5 rots, conj; removable under $a=b$) & 352.3 \\
TFHE bridge (ring switch, KSK, chain, BSK, repack) & 268.7 \\
Automorphism bridge on bottom limbs & 113.2 \\
Subring projection and bank switch keys ($d_{\mathrm{num}}=2$) & 46.1 \\
\midrule
Total (7,695,529,455 bytes / \SI{7.17}{GiB}) & 7,695.5 \\
\bottomrule
\end{tabular}
\end{table}

\section{Security Analysis}
\label{sec:security}

We analyze cryptographic parameter strength (\S\ref{sec:params}), end-to-end
noise margins (\S\ref{sec:margins}), passive metadata exposure
(\S\ref{sec:passive}), and active reaction-attack oracles (\S\ref{sec:reaction}).

\subsection{128-Bit Parameter Security and Cost Models}
\label{sec:params}

\begin{table}[t]
\caption{Lattice-estimator~\cite{aps15} security of every public evaluation key
component (in bits) under three standard cost models: \code{BDGL16}
sieving~\cite{bdgl16}, \code{MATZOV} dual~\cite{matzov22}, and asymptotic
\code{ADPS16} Core-SVP~\cite{adps16}. All active keys clear 128-bit
HE-Standard security.}
\label{tab:params}
\small
\setlength{\tabcolsep}{2.6pt}
\begin{tabular}{@{}lrrlrrr@{}}
\toprule
Component & $n$ & $\log_2 q$ & Secret & BDGL & MATZOV & Core \\
\midrule
CKKS main ring          & 65,536 & 1,730 & ternary   & 129.3 & $\ge 128^*$ & 95.2 \\
CKKS bottom sparse      & 65,536 & 308   & sparse 32 & \multicolumn{3}{c}{MITM 213.2} \\
Subring proj.\ ($d_{\mathrm{num}}{=}2$) & 4,096 & 80 & ternary & 178.5 & 174.6 & 148.3 \\
TFHE LWE key switch     & 840    & 28    & binary    & 135.9 & 133.5 & 114.5 \\
TFHE ring switch        & 2,048  & 28    & ternary   & 261.5 & 254.6 & 241.2 \\
TFHE bootstrapping key  & 2,048  & 52    & ternary   & 140.8 & 138.6 & 111.5 \\
TFHE repacking cols     & 2,048  & 53    & ternary   & 156.9 & 154.2 & 128.8 \\
\midrule
\emph{Rejected: subring $d_{\mathrm{num}}{=}1$} & 4,096 & 108 & ternary & 128.5 & \emph{126.9} & 96.9 \\
\bottomrule
\end{tabular}
\\[2pt]
\raggedright\footnotesize $^*$Main ring meets the Homomorphic Encryption
Standard 128-bit cap ($\log_2(QP)=1{,}730 \le 1{,}747$; \code{BDGL16} primal
129.3\,b, dual 130.4\,b). Bottom-limb automorphism bridge and large-ring
repacking exceed 200\,bits in every model.
\end{table}

We audited every lattice instance in \sys using the Lattice
Estimator~\cite{aps15} (Table~\ref{tab:params}). Under the Homomorphic
Encryption Standard~\cite{hestandard18} and \code{BDGL16} sieving cost
model~\cite{bdgl16}, \emph{every active component achieves at least 128-bit
security}: the binding instance is Perseus's inherited \code{n32sph} CKKS main
ring at \textbf{129.3\,bits} (\code{BDGL16} primal; 130.4\,bits dual, with
$\log_2(QP)=1{,}730.0 \le 1{,}747$), while every TFHE and subring key clears
\textbf{133.5\,bits} under both \code{BDGL16} and \code{MATZOV}~\cite{matzov22}.

Notably, this audit caught and eliminated a borderline subring parameter set:
an initial single-digit ($d_{\mathrm{num}}=1$, $\log_2(QP)=108$) subring
prototype passed \code{BDGL16} (128.5\,bits) but \emph{failed} \code{MATZOV} at
126.9\,bits (bottom row of Table~\ref{tab:params}). Upgrading to
$d_{\mathrm{num}}=2$ ($\log_2(QP)=80$) raised subring security to 174.6\,bits
\code{MATZOV} / 178.5\,bits \code{BDGL16} without changing $D=4{,}096$.

For completeness, Table~\ref{tab:params} also includes asymptotic \code{ADPS16}
Core-SVP estimates~\cite{adps16}, which omit polynomial and memory overheads
(95.2\,bits on Perseus's \code{n32sph} main ring; 111.5--148.3\,bits on TFHE
and subring keys;~\cite{secguidelines24}). The sparse bottom secret ($h=32$) is
confined to a 308-bit modulus with wide-error shift $t=181$ via sparse-secret
encapsulation~\cite{bossuat22}, where lattice attacks are infeasible and
combinatorial MITM costs 213.2\,bits (dense-key subring
encapsulation~\cite{ma25} provides a drop-in upgrade). As in all bootstrapped
FHE, evaluation keys assume circular security.

\subsection{End-to-End Noise Margins}
\label{sec:margins}

Discrete decision exactness rests on wide noise margins. After CKKS-to-LWE
switching, PBS inputs carry $\sigma_m\approx 6.0\times 10^{-3}$ in torus units
against half-margins of $0.05$ in \code{wide\_norm} ($8.3\sigma$, failure
probability $\approx 10^{-16}$ per lookup), $0.045$ in Stage-E class flags
($>7.5\sigma$), and $0.125$ in the quarter tournament ($>20\sigma$). Two cubic
polishing steps compress PBS noise ($\sigma\approx 3.5\times 10^{-4}$) to
$(3.5\times 10^{-4})^4\approx 1.5\times 10^{-14}$, yielding empirical one-hot
purity $\le \LargeWorstPurity$. The 17 compact output bits decode against
threshold $0.5$ with worst observed error $\LargeWorstBitErr$ in the
\LargeTokens-token sweep (0.0171 across all runs, $>29\times$ margin), giving
\LargeTotalCompact/\LargeTotalCompact\ (100\%) bit-exact decoding with zero
flipped bits across all live B200 runs.

These margins protect the discrete stages only. Upstream CKKS logits carry
$\approx 0.05$ RMS error, so near-tied token flips correlate with encryption
noise. Because an adversary who knows a prompt and observes its decrypted
output holds evidence outside IND-CPA~\cite{limicciancio21,cheon24exact},
decrypted outputs must remain with the client.

\subsection{Passive Server View}
\label{sec:passive}

Under IND-CPA, A1's view is simulatable from public metadata $(p,g)$. Unlike
plaintext LLM services that leak token lengths via packet sizes~\cite{weiss24}
and prompt topics via timing~\cite{carlini24timing,whisperleak25}, every prompt
token here is exactly 2,621,760\,bytes, every output token is 57,188\,bytes,
and every step replays fixed CUDA graphs. Because \sys always runs all $g$
requested decode steps and returns the output in one shot, not even the true
answer length is revealed to the server.

\subsection{Active Reactions: Why Fixed-Length Execution Matters}
\label{sec:reaction}

IND-CPA holds only while the client's externally visible behaviour is
independent of decrypted values (\S\ref{sec:bg-cpad}). Two protocol-level
reaction channels arise in non-interactive FHE LLM inference.

\para{Early end-of-sequence stopping is a 420-request key-recovery oracle.}
Suppose a streaming deployment allows the client to cancel generation as soon
as it decrypts an end-of-sequence (EOS) token. Active adversary A2 replaces the
17 LWE ciphertexts of an output token with crafted ciphertexts: 16 are trivial
zero-mask ciphertexts decrypting under any key to bits of an EOS token ID,
while the 17th sets its mask to a scaled $j$-th unit vector and body chosen so
it decrypts to the final EOS bit if and only if bit $j$ of $\slwe$ equals 1.
Because the client keeps reading until the first EOS token, one request tests
consecutive key bits up to the first `1' bit---recovering 2 bits per request in
expectation, or the entire 840-bit binary key $\slwe$ in roughly 420 requests.
With $\slwe$, A2 decrypts every past and future output token for that client.
This reaction attack~\cite{hall99,chaturvedi24,bian26reaction} needs no noise
analysis and proves that fixed-length generation (running all $g$ steps and
truncating locally) is a cryptographic requirement under IND-CPA, not merely a
length-hiding preference.

\para{Residual one-bit abort channel and path to \cpad.} Seventeen bits address
131,072 identifiers while Llama-3.1 has 128,256 tokens, and the prototype Rust
client asserts $\mathrm{tok}<128{,}256$. A2 can craft a reply that trips this
assertion iff a chosen bit of $\slwe$ is set. Because exiting destroys the
in-memory secret key and forces a fresh keygen, an active server can observe
at most \emph{one} decryption-dependent bit per key set (and the event erases
the key it depended on). Replacing the assertion with a local error that
preserves the session closes this residual channel and is required before
facing A2. Finally, removing client reactions makes IND-CPA sufficient for
single-party use, but does not confer \cpad security when outputs are shared;
achieving \cpad across CKKS$\leftrightarrow$TFHE switching requires ciphertext
hygiene and calibrated noise flooding~\cite{santato26,lmss22,appaware24}.

\section{Evaluation}
\label{sec:eval}

We evaluate six questions on live NVIDIA B200 hardware: single-GPU decode
latency and algorithmic speedup (\S\ref{sec:eval-latency}), communication and
client CPU cost (\S\ref{sec:eval-wire}), token-level fidelity across
\LargeTokens\ live tokens (\S\ref{sec:fidelity}), finite-domain safety under
rare vocabulary outliers (\S\ref{sec:glitch}), tie safety
(\S\ref{sec:eval-ties}), and full 32-layer zero-shortcut batched 128-token
prefill with homomorphic KV handoff (\S\ref{sec:prefill32}), before comparing
against Bel-0 and academic systems (\S\ref{sec:eval-compare}).

\subsection{Methodology}

All experiments execute frozen, unmodified Llama-3.1-8B-Instruct
(8,030,261,248 parameters) on one NVIDIA B200 (\SI{191.5}{GB} memory,
\SI{178.34}{GiB} CUDA arena cap) with strictly separated CPU client and GPU
server processes communicating over a local Unix socket (with server-side
decryption disabled and zero intermediate client rounds). Latencies are
GPU-timed in steady state after CUDA-graph capture. We compare encrypted
selections against four plaintext references---FP64, FP32, BF16, and \emph{poly}
(exact cleartext evaluation of our polynomial circuit)---reporting teacher-forced
top-1 disagreement with 95\% Wilson confidence intervals, KL divergence, and
maximum overridden logit gap $\Delta$.

\subsection{Latency, Speedup, and Memory}
\label{sec:eval-latency}

\begin{table}[t]
\caption{Measured \sys engine performance on one NVIDIA B200 (steady state,
128-token prompt and 32 generated tokens unless noted).}
\label{tab:headline}
\small
\setlength{\tabcolsep}{3.5pt}
\begin{tabular}{@{}lr@{}}
\toprule
\multicolumn{2}{@{}l}{\emph{Time}} \\
Decode step, compact production mode & \SI{945.65}{ms} (1.057\tok) \\
\quad 32-layer 8-stage decoder / 128K argmax & \SI{676.3}{ms} / \SI{268.9}{ms} \\
Decode step, audited (25.6K-tok steady) & \SI{948.53}{ms} (1.054\tok) \\
Batched 128-tok prefill (32L, zero shortcuts) & \SI{46.86}{s} (\SI{143.7}{GiB}) \\
Joint $128\to 32$ (single-process in-VRAM) & \SI{80.64}{s} (\SI{7.07}{ms} D2D) \\
Sequential prefill / wall ($128\to 32$) & $\approx$\SI{676}{ms/tok} / \SI{117.1}{s} \\
Engine startup including key import & \SI{66.9}{s} \\
Client keygen (12 CPU threads) / decrypt & \SI{13.97}{s} / \SI{0.65}{ms/tok} \\
Client round-trips during generation & 0 \\
\midrule
\multicolumn{2}{@{}l}{\emph{GPU Memory \& Communication}} \\
Peak / steady arena VRAM (of \SI{178.34}{GiB}) & 168.13 / \SI{167.60}{GiB} \\
Evaluation keys (one-time per client) & \SI{7.70}{GB} (7,695,529,455 B) \\
Prompt upload (one-shot, 128 tokens) & \SI{320.04}{MiB} (\SI{2.50}{MiB/tok}) \\
Output download, compact 17-bit LWE & \SI{1.75}{MiB} (57,188 B/tok) \\
Output download, audited (selectors + logits) & \SI{257.76}{MiB} (\SI{8.05}{MiB/tok}) \\
\bottomrule
\end{tabular}
\end{table}

\begin{figure}[t]
\centering
\includegraphics[width=\columnwidth]{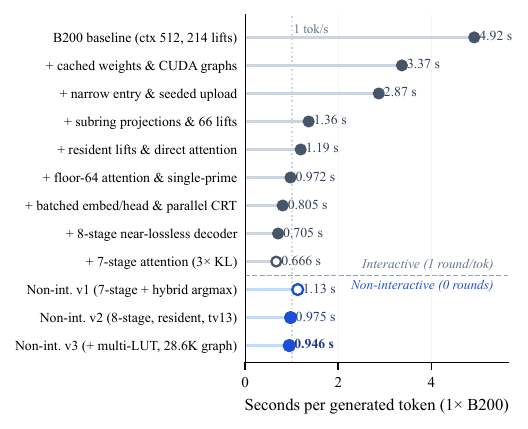}
\caption{End-to-end single-B200 decode latency across optimization stages.
Interactive decoding drops $7.0\times$ from \SI{4.92}{s} to \SI{0.705}{s}
(8-stage) via subring projections and $214\to 66$ lift collapse. Closing the
loop on the server with hybrid argmax reaches \SI{0.946}{s} (1.057\tok) with
zero client rounds. Open markers denote 7-stage attention ($3\times$ higher KL).}
\label{fig:path}
\end{figure}

Table~\ref{tab:headline} and Figure~\ref{fig:path} summarize single-B200
performance. Starting from our context-512 Perseus baseline (\SI{4.92}{s/tok}),
subring-factored projections and $214\to 66$ lift collapse cut interactive
8-stage decode $7.0\times$ to \SI{705.3}{ms/tok} (\SI{666.1}{ms} with 7-stage
attention). Moving token selection and re-embedding onto the GPU initially
costs \SI{472.1}{ms} (\SI{1.128}{s/tok} total); resident lifts, direct
single-PBS normalization, $k_\ell=2$ multi-LUT PBS, and the 28,643-node CUDA
graph reduce argmax $1.76\times$ to \SI{268.9}{ms}, achieving
\SI{945.65}{ms/tok} (1.057\tok) in compact mode---only 34\% slower than
same-host interactive 8-stage decoding while eliminating all per-token round
trips. Steady arena footprint is \SI{167.60}{GiB} (peak \SI{168.13}{GiB},
leaving over \SI{10}{GiB} headroom), and sequential prefill takes
$\approx$\SI{86}{s} for 128 prompt tokens.

\subsection{Communication and Client Cost}
\label{sec:eval-wire}

Per Table~\ref{tab:headline}, compact 17-bit LWE output (\SI{57.2}{kB/tok},
\SI{1.75}{MiB} for 32 tokens) cuts downloads $146.2\times$ relative to audited
transcripts and $91.4\times$ relative to selector-only CKKS return, with zero
bytes exchanged during generation. Client CPU decryption takes \SI{20.82}{ms} for 32 tokens (\SI{0.65}{ms/tok})
versus 739--\SI{890}{ms} in audited mode. One-shot prompt upload sends two
seeded five-limb selector pages per token (\SI{2.50}{MiB/tok}, \SI{320}{MiB}
for 128 tokens), leaving LWE-packed prompt compression as an orthogonal
front-end optimization (\S\ref{sec:discussion}).

\subsection{Fidelity at Scale}
\label{sec:fidelity}

\begin{table}[t]
\caption{Teacher-forced top-1 disagreement against plaintext references with
95\% Wilson confidence intervals and maximum overridden logit gap $\Delta$.}
\label{tab:fidelity}
\small
\setlength{\tabcolsep}{3.0pt}
\begin{tabular}{@{}lrlr@{}}
\toprule
Reference & Dis. & \% [95\% CI] & Max $\Delta$ \\
\midrule
\multicolumn{4}{@{}l}{\emph{623 audited tokens, 14 prompts, context up to 512}} \\
FP32 plaintext & 5 & 0.80 [0.34, 1.86] & 0.268 \\
BF16 plaintext & 8 & 1.28 [0.65, 2.51] & 0.250 \\
Exact polynomial (\code{poly}) & 4 & 0.64 [0.25, 1.64] & 0.038 \\
\emph{Control:} BF16 vs.\ FP32 & 5 & 0.80 [0.34, 1.86] & --- \\
\midrule
\multicolumn{4}{@{}l}{\emph{\LargeTokens\ audited tokens, \LargePrompts\ prompts $\times$ 128 tokens (widened table)}} \\
FP64 plaintext & \LargeFheFpDis & \LargeFheFpPct\ \LargeFheFpCI & \LargeFheFpMaxGap \\
BF16 plaintext & \LargeFheBfDis & \LargeFheBfPct\ \LargeFheBfCI & \LargeFheBfMaxGap \\
Exact polynomial (\code{poly}) & \LargeFhePolyDis & \LargeFhePolyPct\ \LargeFhePolyCI & \LargeFhePolyMaxGap \\
\emph{Control:} \code{poly} vs.\ FP64 & \LargePolyFpDis & \LargePolyFpPct\ \LargePolyFpCI & \LargePolyFpMaxGap \\
\emph{Control:} BF16 vs.\ FP64 & \LargeBfFpDis & \LargeBfFpPct\ \LargeBfFpCI & \LargeBfFpMaxGap \\
\bottomrule
\end{tabular}
\end{table}

Table~\ref{tab:fidelity} reports two live B200 suites. On the 623-token diverse
and full-context ($\mathrm{ctx}=512$) suite spanning 12 domains (chat, Python
and Rust code, arithmetic, WikiText, Korean, French, JSON, multi-turn) plus
$128\to 128$ and $401\to 111$ rollouts, encrypted inference disagrees with FP32
on 5/623 tokens (0.80\%, matching plaintext BF16 vs.\ FP32 identically;
$\mathrm{KL}=1.3\times 10^{-3}$, 11/12 short prompts matching FP32 verbatim).

Across the full \LargeTokens-token widened-table sweep (\LargePrompts\ prompts
$\times$ 128 tokens across seven categories, 8/8 chunks, $0$ exclusions, $0$
non-finite, steady \LargeSteadyMs\,ms/tok over \SI{31058}{s} of continuous B200
execution), three results stand out. First, teacher-forced FHE disagrees with
FP64 on \LargeFheFpPct\% (\LargeFheFpCI, $\mathrm{KL}=\LargeFheFpKL$), closely
tracking plaintext BF16's \LargeBfFpPct\% (\LargeBfFpCI) with overlapping 95\%
Wilson intervals. Second, pure cryptographic and argmax error against
\code{poly} is only \LargeFhePolyPct\% ($\mathrm{KL}=\LargeFhePolyKL$,
$\max\Delta=\LargeFhePolyMaxGap$, zero disagreements $\ge 0.15$ logits)---confirming
that polynomial approximation ($\mathrm{KL}=\LargePolyFpKL$) accounts for over
two-thirds of total divergence and encrypted argmax introduces zero glitches.
Third, in \emph{free-running} 128-token generation against FP64, \sys
\emph{outperforms plaintext BF16}: FHE achieves \LargeFrFhePct\% exact token
match (17,198/\LargeTokens) and \LargeFrExactPrompts\ (39.5\%) full 128-token
verbatim prompts ($\mathrm{PPL}=\LargeFrPplFhe$ vs.\ FP64 \LargeFrPplRef),
compared to plaintext BF16's \LargeFrBfPct\% (16,815/\LargeTokens) and
\LargeFrBfExactPrompts\ (37.0\%) verbatim prompts.

\subsection{Finite-Domain Safety and Glitch-Token Overflow}
\label{sec:glitch}

Small evaluations ($<1{,}000$ tokens) showed zero argmax anomalies. An initial
\DefTokens-token live sweep (75 prompts $\times$ 128 tokens) under the default
Chebyshev table, however, surfaced \DefGlitchFlips\ catastrophic mismatches
($\Delta$ up to 65.16, 0.70\% all / 0.67\% excl.\ glitches vs.\ BF16's 0.57\%)
on a single SQL prompt: despite pristine FHE server logits
($\mathrm{KL}=2.2\times 10^{-6}$ vs.\ FP64), encrypted argmax emitted
Llama-3.1's under-trained glitch token 82000 (\code{".scalablytyped"}).

\begin{figure}[t]
\centering
\includegraphics[width=\columnwidth]{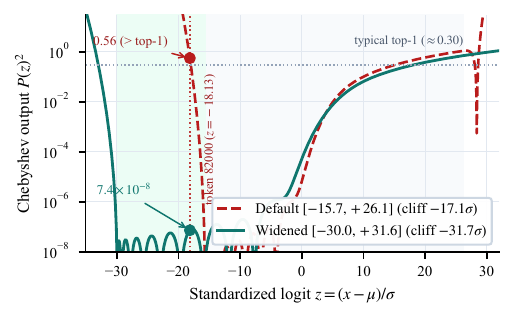}
\caption{Degree-19 Chebyshev $\softplus^2$ tail behaviour. At $z=-18.13$
(glitch token 82000), the default interval explodes past typical top-1 scores
($0.564 > 0.30$); widening the interval and scaling by $0.80$ suppresses it to
$7.4\times 10^{-8}$ and shifts the negative cliff from $-17.1\sigma$ to
$-31.7\sigma$ at zero runtime cost.}
\label{fig:glitch}
\end{figure}

\para{Root cause and zero-cost fix.} At those steps, token 82000 plunged to
standardized logit $z_{\min}=-18.13$. Our default degree-19 Chebyshev table
fitted $\softplus$ on $t=(z-3)/22\in[-0.85,+1.05]$, covering
$z\in[-15.7,+26.1]$. Outside $[-1,1]$, Chebyshev polynomials $T_{19}(\tau)$
grow exponentially: past its left cliff at $-17.1\sigma$, $P(-18.13)$ jumped to
$+0.751$, and Stage-C squaring produced $P^2=0.564$, exceeding the true top-1
token ($\approx 0.30$; Figure~\ref{fig:glitch}). Refitting the startup table to
$0.80\cdot\softplus(14t)/14$ on $t\in[-1.50,+1.30]$ widens safe coverage to
$z\in[-30.0,+31.6]$ (cliff $-31.7\sigma$), drops $P(-18.13)^2$ by
$7.7\times 10^6\times$ to $7.4\times 10^{-8}$, and lowers peak Round-0 norm
$S_{2,r0}$ from $2.83$ to $1.19$---with \emph{zero} binary edits, latency
overhead, or VRAM change.

Live B200 validation with the widened table passes 698/698 tie-stress rows
(all 3 replayed failing rows exact at $0.0000$ gap), recovers 256/256 (100\%)
teacher-forced and free-running verbatim FP64 tokens on the failing code prompts
at \SI{945.58}{ms/tok} (1.058\tok compact), clears all 10 analytical circuit
bounds across 26,240 pre-flight FP32 tokens (Table~\ref{tab:bounds}), and
eliminates every glitch across the full \LargeTokens-token live sweep above
(including Chunk~4, which hit $z_{\min}=-19.51$ and passed with 0 glitches and
15/25 verbatim 128-token prompts versus BF16's 7/25).

\begin{table}[t]
\caption{Complete finite-domain bounds of the encrypted argmax circuit versus
extrema observed over 26,240 FP32 tokens (25,600 diverse + 640 adversarial).}
\label{tab:bounds}
\small
\setlength{\tabcolsep}{2.6pt}
\begin{tabular}{@{}lll@{}}
\toprule
Circuit bound & Safe domain & Observed (26.2K tok) \\
\midrule
Chebyshev (widened) & $z\in[-30.0,+31.6]$ & $[-19.5,+24.9]$ (adv.\ $-23.4$) \\
Mean PBS ($\mathsf{tv}_4$) & $\mu\in[-7.75,+8.60]$ & $[-3.50,+4.40]$ \\
Inv-std PBS ($\mathsf{tv}_5$) & $\sigma < 4.04$ & $[1.49, 3.16]$ \\
Entry scale ($x/64$) & $|x| < 64.0$ & $\max|x|=47.55$ \\
Pad floor ($u_{\mathrm{pad}}$) & $x_{\max} > -19.2$ & $x_{\max} \ge +11.77$ \\
Round-0 norm ($S_{2,r0}$) & $S_{2,r0} < 4.0$ & $\le 1.19$ (was $2.83$) \\
Direct PBS ($r=5..9$) & $S_2 < 1.15$ & $\le 0.810$ \\
\bottomrule
\end{tabular}
\end{table}

\subsection{Tie Safety}
\label{sec:eval-ties}

\begin{table}[t]
\caption{Live B200 encrypted argmax on 695 logit rows (default table; 698/698
pass under widened table). \emph{Valid}: within $0.0625$ logits of the maximum.}
\label{tab:ties}
\small
\setlength{\tabcolsep}{4pt}
\begin{tabular}{@{}lrrrr@{}}
\toprule
Logit vectors & Rows & Exact & Valid & Purity \\
\midrule
Planted 2- to 16-way ties & 150 & 133 & 150 & $2.0\times 10^{-6}$ \\
Real FP32 (min gap 0.0117) & 122 & 122 & 122 & $2.2\times 10^{-6}$ \\
Real BF16 (8 exact ties) & 423 & 423 & 423 & $3.0\times 10^{-6}$ \\
\midrule
Total & 695 & 678 & 695 & $3.0\times 10^{-6}$ \\
\bottomrule
\end{tabular}
\end{table}

Table~\ref{tab:ties} exercises the argmax in server mode on 150 planted 2- to
16-way ties and 545 real logit rows: 695/695 return a valid winner within
$0.0625$ logits with purity $\le 3.0\times 10^{-6}$ and zero blends. Across
all \LargeTotalCompact\ live generated tokens where compact and audited outputs
were cross-checked, compact LWE decoding matched the selector 100\% bit-for-bit.

\subsection{32-Layer Batched Prefill and Single-Process Joint $128\to 32$ Handoff}
\label{sec:prefill32}

To replace sequential prefill (\SI{86.7}{s} for 128 tokens) without breaking
zero-round isolation, we implemented continuous 32-layer zero-shortcut batched
128-token encrypted prefill and unified it with \sys's non-interactive decoder
inside a \emph{single} GPU server process under one shared client secret key
(\code{secret\_on\_server=false}, zero decrypts across all 32 layers and at
KV-cache handoff, zero disk I/O). An initial $c_b=4$ baseline measured
\SI{70.03}{s} compute (\SI{111.0}{s} two-process joint with \SI{4.99}{GB} disk
handoff). Replacing global-memory NTTs with a shared-memory radix-8
\code{ntt4096} bridge, adopting packed linear-transform StC with
\code{evalmod} angle scaling ($c_b=5$, canonical $r_d\le 3$), fusing batched
KV export with early level-drop \code{SinCBoot}, and pruning unused Layer-31
MLP tokens ($0..126$) cut 32-layer prefill by $1.49\times$: across all 32
layers, $d_{\mathrm{num}}=2$ \code{Orbits(4096,1,1)} INT8 Tensor Core linear
bridges take \SI{6.05}{s} (178.5\,b \code{BDGL16} / 174.6\,b \code{MATZOV}),
$K=16$ ring-embedding lifts take \SI{20.31}{s} (down from \SI{34.78}{s}),
batched attention (\code{RoPE}+\code{CCMM} $QK^\top$ + causal softmax + $PV$)
takes \SI{11.74}{s}, BOS-isolated \code{SwiGLU} \SI{2.14}{s}, batched RMSNorm
\SI{1.43}{s}, and 1,536-page GV KV export \SI{3.76}{s}. End-to-end 128-token
encrypted prefill finishes in \textbf{\SI{46.86}{s}} (\SI{1.09}{s} 128-token
embedding + \SI{45.42}{s} 32 layers + \SI{0.35}{s} final RMSNorm, 128K LM
head, and logit pack)---$1.85\times$ faster than sequential and faster than
Perseus's \SI{54.8}{s}.

In the single-process joint server, Phase~1 performs batched $K=16$
exact-integer homomorphic K-page lifts (\SI{4.07}{s} for 504 pages), stages
all encrypted KV pages into a persistent \SI{9.29}{GiB} device slab, releases
the prefill arena (\SI{143.65}{GiB}$\to$\SI{9.91}{GiB}), and hands off to
Phase~2 via a \SI{7.07}{ms} device-to-device copy (\SI{167.93}{GiB} decode
peak). Phase~2 runs 32 autonomous decode steps in \SI{29.69}{s} (initial argmax
\SI{269.4}{ms}, 31 decode steps at \SI{948.6}{ms/tok} = 1.054\tok), completing
full joint $128\to 32$ generation in \textbf{\SI{80.64}{s}} with
\SI{57.2}{kB/tok} compact output (0/1,632 bit errors, $\max$ bit error
$0.0121$, \SI{4.3}{ms} CPU decrypt). Across \code{wiki}, \code{code}, and
\code{chat}, single-process joint execution achieves \textbf{79/79 (100.0\%)}
verbatim BF16 parity (32/32 \code{wiki}, 32/32 \code{code}, 15/15 \code{chat}
to \code{<|eot\_id|>}) and \textbf{74/82 (90.2\%)} exact FP32 prefix (Tok~\#129
KL $6.6\times 10^{-8}$ to $5.4\times 10^{-4}$).

\subsection{Comparison with Other Systems}
\label{sec:eval-compare}

\begin{table*}[t]
\caption{Encrypted generative LLM systems and large-vocabulary argmax
benchmarks (numbers as reported; hardware, context, and key models differ).}
\label{tab:compare}
\small
\setlength{\tabcolsep}{4.0pt}
\begin{tabular}{@{}lllrrcll@{}}
\toprule
System & Workload & Hardware & Prefill (128t) & Decode / Argmax & Rounds & Per-tenant keys & Availability \\
\midrule
AR-HE~\cite{arhe26}        & GPT-2 small    & 1$\times$ H100         & ---          & \SI{544}{s}/tok & 0 & --- & --- \\
ROSETTA~\cite{rosetta26}   & Llama-3-8B     & 1$\times$ A100         & ---          & \SI{311}{s}/tok$^\dagger$ & 1/tok & --- & closed \\
Cachemir~\cite{cachemir26} & Llama-3-8B     & 1$\times$ A100         & ---          & \SI{97}{s}/tok$^\dagger$ & 1/tok & --- & partial \\
Sylph~\cite{sylph26}       & Llama-3-8B     & 8$\times$ RTX PRO 6000 & \SI{20}{s}   & \SI{18}{s}/tok$^\dagger$ & 1/tok & --- & closed \\
Perseus~\cite{perseus26}   & Llama-3-8B     & 1$\times$ RTX PRO 6000 & \SI{54.8}{s} & 6.11--\SI{7.80}{s}/tok & 1/tok & per client & source avail. \\
Bel-0~\cite{bel0}          & Llama-3.1-8B   & 8$\times$ B200         & \SI{4.8}{s}  & \SI{0.59}{s}/tok (1.7\tok) & 0 & shared preview ($\approx$\SI{45}{GB}) & closed \\
\textbf{\sys (ours)}       & Llama-3.1-8B   & 1$\times$ B200         & \textbf{\SI{46.9}{s}} (\SI{86}{s} seq.) & \textbf{\SI{0.946}{s}/tok (1.057\tok)} & \textbf{0} & \textbf{per client (\SI{7.70}{GB})} & source avail. \\
\midrule
NEXUS~\cite{nexus25}       & 128K argmax    & 4$\times$ A100         & --- & \SI{162.8}{s} (\SI{5.09}{s} amort.) & 0 & --- & open \\
CutMax~\cite{cutmax25}     & 152K argmax    & 1$\times$ H100         & --- & \SI{4.61}{s} (continuous) & 0 & --- & open \\
\textbf{\sys argmax}       & 128K argmax    & 1$\times$ B200         & --- & \textbf{\SI{0.269}{s} (tie-safe)} & \textbf{0} & \textbf{0 extra CKKS rots} & source avail. \\
\bottomrule
\end{tabular}
\\[2pt]
\raggedright\footnotesize $^\dagger$Composed from per-block timings rather
than full end-to-end encrypted execution.
\end{table*}

Table~\ref{tab:compare} situates \sys alongside prior encrypted LLM systems and
large-vocabulary argmax circuits. \sys is the first system to cross 1\tok
non-interactively on a frozen 8B-parameter LLM using a \emph{single} GPU and
per-client keys: it accelerates single-GPU Llama-3-8B decoding $5.2\times$ over our B200 port
of Perseus ($6.5\text{--}8.2\times$ over published Perseus on RTX PRO 6000)
while eliminating all per-token client round-trips, surpasses Perseus on
single-GPU 128-token prefill (\SI{46.9}{s} vs.\ \SI{54.8}{s}), and runs
$17.1\times$ faster than CutMax~\cite{cutmax25} on 128K-class argmax while
guaranteeing deterministic tie-breaking with zero extra CKKS rotation keys.
Compared to Belfort's closed-source 8-GPU Bel-0 preview~\cite{bel0}, \sys
delivers 1.057\tok on a single B200 (versus Bel-0's Appendix Fig.~9 estimate of
$\approx 0.2$\tok/user for eight tenants sharing one B200) with $5.8\times$
smaller per-client evaluation keys (\SI{7.70}{GB} vs.\ $\approx$\SI{45}{GB}),
whereas Bel-0 achieves higher 8-GPU raw throughput (1.7\tok), 8-GPU batched
prefill (\SI{4.8}{s} vs.\ our single-GPU \SI{46.9}{s}), compressed prompt
upload ($\approx$\SI{0.5}{MB}), and 0.028\% FP64 disagreement over 304K tokens.

\section{Discussion and Future Work}
\label{sec:discussion}

\para{Further prefill acceleration and compressed prompt upload.} Our optimized
32-layer batched 128-token prefill (\S\ref{sec:prefill32}) runs in \SI{46.9}{s}
(\SI{80.6}{s} single-process joint $128\to 32$), with \code{Lift\_GU} still
accounting for \SI{12.6}{s} (28\%). Keeping MLP intermediates in a smaller
evaluation ring and LWE-packed prompt unpacking can further compress prefill
latency and shrink the \SI{2.50}{MiB/tok} prompt upload by two orders of
magnitude.

\para{Model generality, sampling, and multi-tenancy.} Supporting additional
decoder architectures requires offline range calibration and weight-table
export using the same subring-factorization pipeline; stochastic sampling
extends naturally via encrypted randomness~\cite{cutmax25,hyperion26}; and
on-device key hot-swapping will eliminate the \SI{66.9}{s} engine reload across
tenants' \SI{7.70}{GB} key sets.

\section{Related Work}
\label{sec:related}

\para{Private transformer and LLM inference.} Interactive HE+MPC
protocols~\cite{iron22,bolt24,bumblebee25,sigma24,cryptogen26} incur gigabytes
of multi-round online communication per forward pass. Non-interactive CKKS
inference began on encoder models with NEXUS~\cite{nexus25}, THOR~\cite{thor25},
MOAI~\cite{moai25}, Powerformer~\cite{powerformer25}, and
Euston~\cite{euston26}, while several efforts retrain models with
encryption-friendly activations~\cite{rho25,powersoftmax24}. For frozen 8B
decoders, Cachemir~\cite{cachemir26} introduced KV-cached packing,
ROSETTA~\cite{rosetta26} paired CKKS linear layers with TFHE nonlinearities,
Sylph~\cite{sylph26} scaled multi-GPU prefill, Odin~\cite{odin26} released an
open end-to-end H100 implementation, CKKStream~\cite{ckkstream26} streamed
quantized weights on consumer GPUs, Cerium~\cite{cerium26} and
TurboFHE~\cite{turbofhe26} scaled across multiple GPUs, and
Perseus~\cite{perseus26} reached 6.11--\SI{7.80}{s}/tok interactive decode on
one GPU. Building on cyclotomic field switching~\cite{ghps12}, MLWE
packing~\cite{hermes23}, and Perseus's backend, \sys pushes single-GPU decode
past 1.05\tok \emph{non-interactively}. Complementary GPU
primitives---Cheddar~\cite{cheddar26}, FIDESlib~\cite{fideslib25}, sub-10\,ms
bootstrapping~\cite{tenms26}, GPU functional bootstrapping~\cite{gpufbt26},
and TIGER~\cite{tiger26}---provide further headroom.

\para{Encrypted argmax and scheme switching.} Polynomial comparison
trees~\cite{cheoncompare20,phoenix22,nexus25} and SIMD sorting~\cite{ranking25}
scale poorly to 128K vocabularies; CutMax~\cite{cutmax25} reaches \SI{4.61}{s}
on 152K logits via power standardization but remains continuous on ties.
AR-HE~\cite{arhe26} closed the generation loop on GPT-2 small at
\SI{544}{s/tok}, and Bel-0~\cite{bel0} demonstrated closed-source 8-GPU
Llama-3.1-8B serving at 1.7\tok. Using CHIMERA/PEGASUS
switching~\cite{chimera20,pegasus21} strictly for scalar normalizers and
Stage-E discrete decisions yields tie-safe 128K argmax in \SI{268.9}{ms}.
CKKS bit-level and functional bootstrapping~\cite{bitsckks24,funcboot25,bleach24}
could eventually replace TFHE in Stage~E and remove scheme switching from the
security argument.

\para{FHE deployment security.} The \cpad
literature~\cite{limicciancio21,lmss22,cheon24exact,checri24,guo24,appaware24,santato26,sok26}
and reaction attacks~\cite{chaturvedi24,bian26reaction} establish that client
protocol behaviour determines whether IND-CPA holds in practice, complementing
plaintext LLM side-channel work~\cite{weiss24,carlini24timing,whisperleak25}
and recent TEE interposer breaks~\cite{teefail26,batteringram26,applepcc24}.

\section{Conclusion}
\label{sec:conclusion}

Encrypted autoregressive generation on a frozen 8-billion-parameter language
model now exceeds one token per second on a single GPU with zero client
round-trips, per-client keys, and 128-bit HE-Standard security. \sys achieves
this through subring-factored linear projections and $214\to 66$ bootstrap
collapse to break HBM bandwidth walls; tie-safe hybrid CKKS/TFHE argmax with
zero-key-overhead 17-bit LWE output extraction to close the autoregressive
loop cleanly; systematic finite-domain safety auditing that caught and fixed
deterministic glitch-token Chebyshev overflow at zero cost; and fixed-length
execution to deny active servers an early-stopping key-recovery oracle.

\bibliographystyle{ACM-Reference-Format}
\bibliography{refs}


\begin{thebibliography}{82}


\ifx \showCODEN    \undefined \def \showCODEN     #1{\unskip}     \fi
\ifx \showDOI      \undefined \def \showDOI       #1{#1}\fi
\ifx \showISBNx    \undefined \def \showISBNx     #1{\unskip}     \fi
\ifx \showISBNxiii \undefined \def \showISBNxiii  #1{\unskip}     \fi
\ifx \showISSN     \undefined \def \showISSN      #1{\unskip}     \fi
\ifx \showLCCN     \undefined \def \showLCCN      #1{\unskip}     \fi
\ifx \shownote     \undefined \def \shownote      #1{#1}          \fi
\ifx \showarticletitle \undefined \def \showarticletitle #1{#1}   \fi
\ifx \showURL      \undefined \def \showURL       {\relax}        \fi
\providecommand\bibfield[2]{#2}
\providecommand\bibinfo[2]{#2}
\providecommand\natexlab[1]{#1}
\providecommand\showeprint[2][]{arXiv:#2}

\bibitem[Agull{\'o}-Domingo et~al\mbox{.}(2026)]%
        {gpufbt26}
\bibfield{author}{\bibinfo{person}{Carlos Agull{\'o}-Domingo},
  \bibinfo{person}{Carlo Pascoe}, \bibinfo{person}{{\'O}scar Vera-L{\'o}pez},
  \bibinfo{person}{Andreea Alexandru}, \bibinfo{person}{Ahmad~Al Badawi},
  \bibinfo{person}{Jos{\'e}~L. Abell{\'a}n}, {and} \bibinfo{person}{Yuriy
  Polyakov}.} \bibinfo{year}{2026}\natexlab{}.
\newblock \bibinfo{title}{High Throughput Meets Low Latency: {CKKS} Functional
  Bootstrapping on {GPUs}}.
\newblock \bibinfo{howpublished}{Cryptology ePrint Archive, Paper 2026/2989}.
\newblock


\bibitem[Agull{\'o}-Domingo et~al\mbox{.}(2025)]%
        {fideslib25}
\bibfield{author}{\bibinfo{person}{Carlos Agull{\'o}-Domingo},
  \bibinfo{person}{{\'O}scar Vera-L{\'o}pez}, \bibinfo{person}{Seyda Guzelhan},
  \bibinfo{person}{Lohit Daksha}, \bibinfo{person}{Aymane~El Jerari},
  \bibinfo{person}{Kaustubh Shivdikar}, \bibinfo{person}{Rashmi Agrawal},
  \bibinfo{person}{David Kaeli}, \bibinfo{person}{Ajay Joshi}, {and}
  \bibinfo{person}{Jos{\'e}~L. Abell{\'a}n}.} \bibinfo{year}{2025}\natexlab{}.
\newblock \showarticletitle{{FIDESlib}: A Fully-Fledged Open-Source {FHE}
  Library for Efficient {CKKS} on {GPU}s}. In \bibinfo{booktitle}{\emph{IEEE
  International Symposium on Performance Analysis of Systems and Software
  (ISPASS)}}.
\newblock
\urldef\tempurl%
\url{https://doi.org/10.1109/ISPASS64960.2025.00045}
\showDOI{\tempurl}


\bibitem[Albrecht et~al\mbox{.}(2018)]%
        {hestandard18}
\bibfield{author}{\bibinfo{person}{Martin Albrecht}, \bibinfo{person}{Melissa
  Chase}, \bibinfo{person}{Hao Chen}, \bibinfo{person}{Jintai Ding},
  \bibinfo{person}{Shafi Goldwasser}, \bibinfo{person}{Sergey Gorbunov},
  \bibinfo{person}{Shai Halevi}, \bibinfo{person}{Jeffrey Hoffstein},
  \bibinfo{person}{Kim Laine}, \bibinfo{person}{Kristin Lauter},
  \bibinfo{person}{Satya Lokam}, \bibinfo{person}{Daniele Micciancio},
  \bibinfo{person}{Dustin Moody}, \bibinfo{person}{Travis Morrison},
  \bibinfo{person}{Amit Sahai}, {and} \bibinfo{person}{Vinod Vaikuntanathan}.}
  \bibinfo{year}{2018}\natexlab{}.
\newblock \bibinfo{title}{Homomorphic Encryption Standard}.
\newblock \bibinfo{howpublished}{HomomorphicEncryption.org}.
\newblock


\bibitem[Albrecht et~al\mbox{.}(2015)]%
        {aps15}
\bibfield{author}{\bibinfo{person}{Martin~R. Albrecht}, \bibinfo{person}{Rachel
  Player}, {and} \bibinfo{person}{Sam Scott}.} \bibinfo{year}{2015}\natexlab{}.
\newblock \showarticletitle{On the Concrete Hardness of Learning with Errors}.
\newblock \bibinfo{journal}{\emph{Journal of Mathematical Cryptology}}
  \bibinfo{volume}{9}, \bibinfo{number}{3} (\bibinfo{year}{2015}).
\newblock


\bibitem[Alexandru et~al\mbox{.}(2024)]%
        {appaware24}
\bibfield{author}{\bibinfo{person}{Andreea Alexandru},
  \bibinfo{person}{Ahmad~Al Badawi}, \bibinfo{person}{Daniele Micciancio},
  {and} \bibinfo{person}{Yuriy Polyakov}.} \bibinfo{year}{2024}\natexlab{}.
\newblock \bibinfo{title}{Application-Aware Approximate Homomorphic Encryption:
  Configuring {FHE} for Practical Use}.
\newblock \bibinfo{howpublished}{Cryptology ePrint Archive, Paper 2024/203}.
\newblock


\bibitem[Alexandru et~al\mbox{.}(2025)]%
        {funcboot25}
\bibfield{author}{\bibinfo{person}{Andreea Alexandru}, \bibinfo{person}{Andrey
  Kim}, {and} \bibinfo{person}{Yuriy Polyakov}.}
  \bibinfo{year}{2025}\natexlab{}.
\newblock \showarticletitle{General Functional Bootstrapping Using {CKKS}}. In
  \bibinfo{booktitle}{\emph{Advances in Cryptology -- CRYPTO 2025}}.
\newblock


\bibitem[Alkim et~al\mbox{.}(2016)]%
        {adps16}
\bibfield{author}{\bibinfo{person}{Erdem Alkim}, \bibinfo{person}{L{\'e}o
  Ducas}, \bibinfo{person}{Thomas P{\"o}ppelmann}, {and} \bibinfo{person}{Peter
  Schwabe}.} \bibinfo{year}{2016}\natexlab{}.
\newblock \showarticletitle{Post-quantum Key Exchange -- A New Hope}. In
  \bibinfo{booktitle}{\emph{25th USENIX Security Symposium}}.
\newblock


\bibitem[{Apple Security Engineering and Architecture}(2024)]%
        {applepcc24}
\bibfield{author}{\bibinfo{person}{{Apple Security Engineering and
  Architecture}}.} \bibinfo{year}{2024}\natexlab{}.
\newblock \bibinfo{title}{Private Cloud Compute: A New Frontier for {AI}
  Privacy in the Cloud}.
\newblock \bibinfo{howpublished}{Apple Security Research blog}.
\newblock


\bibitem[Avitan et~al\mbox{.}(2025)]%
        {cutmax25}
\bibfield{author}{\bibinfo{person}{Matan Avitan}, \bibinfo{person}{Moran
  Baruch}, \bibinfo{person}{Nir Drucker}, \bibinfo{person}{Itamar Zimerman},
  {and} \bibinfo{person}{Yoav Goldberg}.} \bibinfo{year}{2025}\natexlab{}.
\newblock \showarticletitle{Efficient Decoding Methods for Language Models on
  Encrypted Data}. In \bibinfo{booktitle}{\emph{Findings of the International
  Joint Conference on Natural Language Processing and the Asia-Pacific Chapter
  of the Association for Computational Linguistics (IJCNLP-AACL)}}.
\newblock


\bibitem[Badawi et~al\mbox{.}(2026)]%
        {sok26}
\bibfield{author}{\bibinfo{person}{Ahmad~Al Badawi}, \bibinfo{person}{Andreea
  Alexandru}, \bibinfo{person}{Yuriy Polyakov}, {and} \bibinfo{person}{Vinod
  Vaikuntanathan}.} \bibinfo{year}{2026}\natexlab{}.
\newblock \bibinfo{title}{{SoK}: Private {LLM} Inference using Approximate
  Homomorphic Encryption}.
\newblock \bibinfo{howpublished}{Cryptology ePrint Archive, Paper 2026/935}.
\newblock


\bibitem[Bae et~al\mbox{.}(2023)]%
        {hermes23}
\bibfield{author}{\bibinfo{person}{Youngjin Bae}, \bibinfo{person}{Jung~Hee
  Cheon}, \bibinfo{person}{Jaehyung Kim}, \bibinfo{person}{Jai~Hyun Park},
  {and} \bibinfo{person}{Damien Stehl{\'e}}.} \bibinfo{year}{2023}\natexlab{}.
\newblock \bibinfo{title}{{HERMES}: Efficient Ring Packing using {MLWE}
  Ciphertexts and Application to Transciphering}.
\newblock \bibinfo{howpublished}{Cryptology ePrint Archive, Paper 2023/1244}.
\newblock


\bibitem[Bae et~al\mbox{.}(2024)]%
        {bitsckks24}
\bibfield{author}{\bibinfo{person}{Youngjin Bae}, \bibinfo{person}{Jung~Hee
  Cheon}, \bibinfo{person}{Jaehyung Kim}, {and} \bibinfo{person}{Damien
  Stehl{\'e}}.} \bibinfo{year}{2024}\natexlab{}.
\newblock \showarticletitle{Bootstrapping Bits with {CKKS}}. In
  \bibinfo{booktitle}{\emph{Advances in Cryptology -- EUROCRYPT 2024}}.
\newblock


\bibitem[Becker et~al\mbox{.}(2016)]%
        {bdgl16}
\bibfield{author}{\bibinfo{person}{Anja Becker}, \bibinfo{person}{L{\'e}o
  Ducas}, \bibinfo{person}{Nicolas Gama}, {and} \bibinfo{person}{Thijs
  Laarhoven}.} \bibinfo{year}{2016}\natexlab{}.
\newblock \showarticletitle{New Directions in Nearest Neighbor Searching with
  Applications to Lattice Sieving}. In \bibinfo{booktitle}{\emph{Proceedings of
  the 27th Annual ACM-SIAM Symposium on Discrete Algorithms (SODA)}}.
\newblock


\bibitem[{Belfort}(2026)]%
        {bel0}
\bibfield{author}{\bibinfo{person}{{Belfort}}.}
  \bibinfo{year}{2026}\natexlab{}.
\newblock \bibinfo{title}{Introducing {Bel-0}: An {LLM} That Runs on Encrypted
  Data}.
\newblock \bibinfo{howpublished}{White paper,
  \url{https://bel.belfortlabs.com/about}}.
\newblock


\bibitem[Bian et~al\mbox{.}(2026)]%
        {bian26reaction}
\bibfield{author}{\bibinfo{person}{Song Bian}, \bibinfo{person}{Hyeongmin
  Choe}, \bibinfo{person}{Jiseung Kim}, {and} \bibinfo{person}{Changmin Lee}.}
  \bibinfo{year}{2026}\natexlab{}.
\newblock \bibinfo{title}{Reaction Attack on {CKKS} Deployments with
  Asymptotically Optimal Query Complexity}.
\newblock
\newblock
\showeprint[arxiv]{2610.21127}~[cs.CR]


\bibitem[Bleichenbacher(1998)]%
        {bleichenbacher98}
\bibfield{author}{\bibinfo{person}{Daniel Bleichenbacher}.}
  \bibinfo{year}{1998}\natexlab{}.
\newblock \showarticletitle{Chosen Ciphertext Attacks Against Protocols Based
  on the {RSA} Encryption Standard {PKCS} \#1}. In
  \bibinfo{booktitle}{\emph{Advances in Cryptology -- CRYPTO '98}}.
\newblock


\bibitem[Bossuat et~al\mbox{.}(2024)]%
        {secguidelines24}
\bibfield{author}{\bibinfo{person}{Jean-Philippe Bossuat},
  \bibinfo{person}{Rosario Cammarota}, \bibinfo{person}{Ilaria Chillotti},
  \bibinfo{person}{Benjamin~R. Curtis}, \bibinfo{person}{Wei Dai},
  \bibinfo{person}{Huijing Gong}, \bibinfo{person}{Erin Hales},
  \bibinfo{person}{Duhyeong Kim}, \bibinfo{person}{Bryan Kumara},
  \bibinfo{person}{Changmin Lee}, {et~al\mbox{.}}}
  \bibinfo{year}{2024}\natexlab{}.
\newblock \showarticletitle{Security Guidelines for Implementing Homomorphic
  Encryption}.
\newblock \bibinfo{journal}{\emph{IACR Communications in Cryptology}}
  \bibinfo{volume}{1}, \bibinfo{number}{4} (\bibinfo{year}{2024}).
\newblock


\bibitem[Bossuat et~al\mbox{.}(2021)]%
        {bossuat21}
\bibfield{author}{\bibinfo{person}{Jean-Philippe Bossuat},
  \bibinfo{person}{Christian Mouchet}, \bibinfo{person}{Juan
  Troncoso-Pastoriza}, {and} \bibinfo{person}{Jean-Pierre Hubaux}.}
  \bibinfo{year}{2021}\natexlab{}.
\newblock \showarticletitle{Efficient Bootstrapping for Approximate Homomorphic
  Encryption with Non-sparse Keys}. In \bibinfo{booktitle}{\emph{Advances in
  Cryptology -- EUROCRYPT 2021}}.
\newblock


\bibitem[Bossuat et~al\mbox{.}(2022)]%
        {bossuat22}
\bibfield{author}{\bibinfo{person}{Jean-Philippe Bossuat},
  \bibinfo{person}{Juan Troncoso-Pastoriza}, {and} \bibinfo{person}{Jean-Pierre
  Hubaux}.} \bibinfo{year}{2022}\natexlab{}.
\newblock \showarticletitle{Bootstrapping for Approximate Homomorphic
  Encryption with Negligible Failure-Probability by Using Sparse-Secret
  Encapsulation}. In \bibinfo{booktitle}{\emph{Applied Cryptography and Network
  Security -- ACNS 2022}}.
\newblock


\bibitem[Boura et~al\mbox{.}(2020)]%
        {chimera20}
\bibfield{author}{\bibinfo{person}{Christina Boura}, \bibinfo{person}{Nicolas
  Gama}, \bibinfo{person}{Mariya Georgieva}, {and} \bibinfo{person}{Dimitar
  Jetchev}.} \bibinfo{year}{2020}\natexlab{}.
\newblock \showarticletitle{{CHIMERA}: Combining Ring-{LWE}-based Fully
  Homomorphic Encryption Schemes}.
\newblock \bibinfo{journal}{\emph{Journal of Mathematical Cryptology}}
  \bibinfo{volume}{14}, \bibinfo{number}{1} (\bibinfo{year}{2020}).
\newblock


\bibitem[Carlini and Nasr(2024)]%
        {carlini24timing}
\bibfield{author}{\bibinfo{person}{Nicholas Carlini} {and}
  \bibinfo{person}{Milad Nasr}.} \bibinfo{year}{2024}\natexlab{}.
\newblock \bibinfo{title}{Remote Timing Attacks on Efficient Language Model
  Inference}.
\newblock
\newblock
\showeprint[arxiv]{2410.17175}~[cs.CR]


\bibitem[Carpov et~al\mbox{.}(2019)]%
        {multivalue19}
\bibfield{author}{\bibinfo{person}{Sergiu Carpov}, \bibinfo{person}{Malika
  Izabach{\`e}ne}, {and} \bibinfo{person}{Victor Mollimard}.}
  \bibinfo{year}{2019}\natexlab{}.
\newblock \showarticletitle{New Techniques for Multi-value Input Homomorphic
  Evaluation and Applications}. In \bibinfo{booktitle}{\emph{Topics in
  Cryptology -- CT-RSA 2019}}.
\newblock


\bibitem[Chaturvedi et~al\mbox{.}(2024)]%
        {chaturvedi24}
\bibfield{author}{\bibinfo{person}{Bhuvnesh Chaturvedi},
  \bibinfo{person}{Anirban Chakraborty}, \bibinfo{person}{Ayantika Chatterjee},
  {and} \bibinfo{person}{Debdeep Mukhopadhyay}.}
  \bibinfo{year}{2024}\natexlab{}.
\newblock \showarticletitle{``{A}sk and Thou Shall Receive'': Reaction-Based
  Full Key Recovery Attacks on {FHE}}. In \bibinfo{booktitle}{\emph{Computer
  Security -- ESORICS 2024}}.
\newblock


\bibitem[Checri et~al\mbox{.}(2024)]%
        {checri24}
\bibfield{author}{\bibinfo{person}{Marina Checri}, \bibinfo{person}{Renaud
  Sirdey}, \bibinfo{person}{Aymen Boudguiga}, {and} \bibinfo{person}{Jean-Paul
  Bultel}.} \bibinfo{year}{2024}\natexlab{}.
\newblock \showarticletitle{On the Practical {CPA\textsuperscript{D}} Security
  of ``Exact'' and Threshold {FHE} Schemes and Libraries}. In
  \bibinfo{booktitle}{\emph{Advances in Cryptology -- CRYPTO 2024}}.
\newblock
\urldef\tempurl%
\url{https://doi.org/10.1007/978-3-031-68382-4_1}
\showDOI{\tempurl}


\bibitem[Chen et~al\mbox{.}(2026)]%
        {tiger26}
\bibfield{author}{\bibinfo{person}{Guoci Chen}, \bibinfo{person}{Xiurui Pan},
  \bibinfo{person}{Qiao Li}, {and} \bibinfo{person}{Bo Mao}.}
  \bibinfo{year}{2026}\natexlab{}.
\newblock \bibinfo{title}{{GPU} Acceleration of {TFHE}-Based High-Precision
  Nonlinear Layers for Encrypted {LLM} Inference}.
\newblock
\newblock
\showeprint[arxiv]{2604.04783}~[cs.CR]


\bibitem[Cheon et~al\mbox{.}(2024)]%
        {cheon24exact}
\bibfield{author}{\bibinfo{person}{Jung~Hee Cheon}, \bibinfo{person}{Hyeongmin
  Choe}, \bibinfo{person}{Alain Passel{\`e}gue}, \bibinfo{person}{Damien
  Stehl{\'e}}, {and} \bibinfo{person}{Elias Suvanto}.}
  \bibinfo{year}{2024}\natexlab{}.
\newblock \showarticletitle{Attacks Against the {IND-CPA\textsuperscript{D}}
  Security of Exact {FHE} Schemes}. In \bibinfo{booktitle}{\emph{Proceedings of
  the ACM SIGSAC Conference on Computer and Communications Security (CCS)}}.
\newblock
\urldef\tempurl%
\url{https://doi.org/10.1145/3658644.3690341}
\showDOI{\tempurl}


\bibitem[Cheon et~al\mbox{.}(2018a)]%
        {ckksboot18}
\bibfield{author}{\bibinfo{person}{Jung~Hee Cheon}, \bibinfo{person}{Kyoohyung
  Han}, \bibinfo{person}{Andrey Kim}, \bibinfo{person}{Miran Kim}, {and}
  \bibinfo{person}{Yongsoo Song}.} \bibinfo{year}{2018}\natexlab{a}.
\newblock \showarticletitle{Bootstrapping for Approximate Homomorphic
  Encryption}. In \bibinfo{booktitle}{\emph{Advances in Cryptology -- EUROCRYPT
  2018}}.
\newblock
\urldef\tempurl%
\url{https://doi.org/10.1007/978-3-319-78381-9_14}
\showDOI{\tempurl}


\bibitem[Cheon et~al\mbox{.}(2018b)]%
        {rnsckks18}
\bibfield{author}{\bibinfo{person}{Jung~Hee Cheon}, \bibinfo{person}{Kyoohyung
  Han}, \bibinfo{person}{Andrey Kim}, \bibinfo{person}{Miran Kim}, {and}
  \bibinfo{person}{Yongsoo Song}.} \bibinfo{year}{2018}\natexlab{b}.
\newblock \showarticletitle{A Full {RNS} Variant of Approximate Homomorphic
  Encryption}. In \bibinfo{booktitle}{\emph{Selected Areas in Cryptography --
  SAC 2018}}.
\newblock


\bibitem[Cheon et~al\mbox{.}(2017)]%
        {ckks17}
\bibfield{author}{\bibinfo{person}{Jung~Hee Cheon}, \bibinfo{person}{Andrey
  Kim}, \bibinfo{person}{Miran Kim}, {and} \bibinfo{person}{Yongsoo Song}.}
  \bibinfo{year}{2017}\natexlab{}.
\newblock \showarticletitle{Homomorphic Encryption for Arithmetic of
  Approximate Numbers}. In \bibinfo{booktitle}{\emph{Advances in Cryptology --
  ASIACRYPT 2017}}.
\newblock
\urldef\tempurl%
\url{https://doi.org/10.1007/978-3-319-70694-8_15}
\showDOI{\tempurl}


\bibitem[Cheon et~al\mbox{.}(2020)]%
        {cheoncompare20}
\bibfield{author}{\bibinfo{person}{Jung~Hee Cheon}, \bibinfo{person}{Dongwoo
  Kim}, {and} \bibinfo{person}{Duhyeong Kim}.} \bibinfo{year}{2020}\natexlab{}.
\newblock \showarticletitle{Efficient Homomorphic Comparison Methods with
  Optimal Complexity}. In \bibinfo{booktitle}{\emph{Advances in Cryptology --
  ASIACRYPT 2020}}.
\newblock


\bibitem[Chillotti et~al\mbox{.}(2020)]%
        {tfhe20}
\bibfield{author}{\bibinfo{person}{Ilaria Chillotti}, \bibinfo{person}{Nicolas
  Gama}, \bibinfo{person}{Mariya Georgieva}, {and} \bibinfo{person}{Malika
  Izabach{\`e}ne}.} \bibinfo{year}{2020}\natexlab{}.
\newblock \showarticletitle{{TFHE}: Fast Fully Homomorphic Encryption over the
  Torus}.
\newblock \bibinfo{journal}{\emph{Journal of Cryptology}}  \bibinfo{volume}{33}
  (\bibinfo{year}{2020}).
\newblock


\bibitem[Chillotti et~al\mbox{.}(2021a)]%
        {pbs21}
\bibfield{author}{\bibinfo{person}{Ilaria Chillotti}, \bibinfo{person}{Marc
  Joye}, {and} \bibinfo{person}{Pascal Paillier}.}
  \bibinfo{year}{2021}\natexlab{a}.
\newblock \showarticletitle{Programmable Bootstrapping Enables Efficient
  Homomorphic Inference of Deep Neural Networks}. In
  \bibinfo{booktitle}{\emph{Cyber Security Cryptography and Machine Learning --
  CSCML 2021}}.
\newblock


\bibitem[Chillotti et~al\mbox{.}(2021b)]%
        {manylut21}
\bibfield{author}{\bibinfo{person}{Ilaria Chillotti}, \bibinfo{person}{Damien
  Ligier}, \bibinfo{person}{Jean-Baptiste Orfila}, {and}
  \bibinfo{person}{Samuel Tap}.} \bibinfo{year}{2021}\natexlab{b}.
\newblock \showarticletitle{Improved Programmable Bootstrapping with Larger
  Precision and Efficient Arithmetic Circuits for {TFHE}}. In
  \bibinfo{booktitle}{\emph{Advances in Cryptology -- ASIACRYPT 2021}}.
\newblock


\bibitem[Choi et~al\mbox{.}(2026)]%
        {cheddar26}
\bibfield{author}{\bibinfo{person}{Wonseok Choi}, \bibinfo{person}{Jongmin
  Kim}, {and} \bibinfo{person}{Jung~Ho Ahn}.} \bibinfo{year}{2026}\natexlab{}.
\newblock \showarticletitle{Cheddar: A Swift Fully Homomorphic Encryption
  Library Designed for {GPU} Architectures}. In
  \bibinfo{booktitle}{\emph{Proceedings of the 31st ACM International
  Conference on Architectural Support for Programming Languages and Operating
  Systems (ASPLOS)}}.
\newblock


\bibitem[Chuang et~al\mbox{.}(2026)]%
        {teefail26}
\bibfield{author}{\bibinfo{person}{Jalen Chuang}, \bibinfo{person}{Alex Seto},
  \bibinfo{person}{Nicolas Berrios}, \bibinfo{person}{Stephan van Schaik},
  \bibinfo{person}{Christina Garman}, {and} \bibinfo{person}{Daniel Genkin}.}
  \bibinfo{year}{2026}\natexlab{}.
\newblock \showarticletitle{{TEE.fail}: Breaking Trusted Execution Environments
  via {DDR5} Memory Bus Interposition}. In \bibinfo{booktitle}{\emph{IEEE
  Symposium on Security and Privacy (S\&P)}}.
\newblock


\bibitem[Drucker et~al\mbox{.}(2024)]%
        {bleach24}
\bibfield{author}{\bibinfo{person}{Nir Drucker}, \bibinfo{person}{Guy
  Moshkowich}, \bibinfo{person}{Tomer Pelleg}, {and} \bibinfo{person}{Hayim
  Shaul}.} \bibinfo{year}{2024}\natexlab{}.
\newblock \showarticletitle{{BLEACH}: Cleaning Errors in Discrete Computations
  over {CKKS}}.
\newblock \bibinfo{journal}{\emph{Journal of Cryptology}}  \bibinfo{volume}{37}
  (\bibinfo{year}{2024}).
\newblock


\bibitem[Ducas and Micciancio(2015)]%
        {fhew15}
\bibfield{author}{\bibinfo{person}{L{\'e}o Ducas} {and}
  \bibinfo{person}{Daniele Micciancio}.} \bibinfo{year}{2015}\natexlab{}.
\newblock \showarticletitle{{FHEW}: Bootstrapping Homomorphic Encryption in
  Less Than a Second}. In \bibinfo{booktitle}{\emph{Advances in Cryptology --
  EUROCRYPT 2015}}.
\newblock


\bibitem[Fan et~al\mbox{.}(2026)]%
        {odin26}
\bibfield{author}{\bibinfo{person}{Yuhang Fan}, \bibinfo{person}{Yusi Chen},
  \bibinfo{person}{Kanyu Ye}, {and} \bibinfo{person}{Zhuoran Ji}.}
  \bibinfo{year}{2026}\natexlab{}.
\newblock \bibinfo{title}{An Open-Source End-to-End {FHE} Implementation for
  Privacy-Preserving {Llama 3 8B} Inference}.
\newblock
\newblock
\showeprint[arxiv]{2609.12378}~[cs.CR]


\bibitem[Gao et~al\mbox{.}(2026)]%
        {euston26}
\bibfield{author}{\bibinfo{person}{Xinwen Gao}, \bibinfo{person}{Shaojing Fu},
  \bibinfo{person}{Lin Liu}, \bibinfo{person}{Zhuotao Liu},
  \bibinfo{person}{Yuchuan Luo}, {and} \bibinfo{person}{Yongjun Wang}.}
  \bibinfo{year}{2026}\natexlab{}.
\newblock \bibinfo{title}{Euston: Efficient and User-Friendly Secure
  Transformer Inference with Non-Interactivity}.
\newblock \bibinfo{howpublished}{Cryptology ePrint Archive, Paper 2026/046}.
\newblock


\bibitem[Gentry(2009)]%
        {gentry09}
\bibfield{author}{\bibinfo{person}{Craig Gentry}.}
  \bibinfo{year}{2009}\natexlab{}.
\newblock \showarticletitle{Fully Homomorphic Encryption Using Ideal Lattices}.
  In \bibinfo{booktitle}{\emph{Proceedings of the 41st Annual ACM Symposium on
  Theory of Computing (STOC)}}.
\newblock
\urldef\tempurl%
\url{https://doi.org/10.1145/1536414.1536440}
\showDOI{\tempurl}


\bibitem[Gentry et~al\mbox{.}(2012)]%
        {ghps12}
\bibfield{author}{\bibinfo{person}{Craig Gentry}, \bibinfo{person}{Shai
  Halevi}, \bibinfo{person}{Chris Peikert}, {and} \bibinfo{person}{Nigel~P.
  Smart}.} \bibinfo{year}{2012}\natexlab{}.
\newblock \bibinfo{title}{Field Switching in {BGV}-Style Homomorphic
  Encryption}.
\newblock \bibinfo{howpublished}{Cryptology ePrint Archive, Paper 2012/240}.
\newblock


\bibitem[Grattafiori et~al\mbox{.}(2024)]%
        {llama3}
\bibfield{author}{\bibinfo{person}{Aaron Grattafiori},
  \bibinfo{person}{Abhimanyu Dubey}, \bibinfo{person}{Abhinav Jauhri},
  \bibinfo{person}{Abhinav Pandey}, \bibinfo{person}{Abhishek Kadian},
  \bibinfo{person}{Ahmad Al-Dahle}, \bibinfo{person}{Aiesha Letman},
  \bibinfo{person}{Akhil Mathur}, \bibinfo{person}{Alan Schelten},
  \bibinfo{person}{Alex Vaughan}, {et~al\mbox{.}}}
  \bibinfo{year}{2024}\natexlab{}.
\newblock \bibinfo{title}{The {Llama} 3 Herd of Models}.
\newblock
\newblock
\showeprint[arxiv]{2407.21783}~[cs.AI]


\bibitem[Guo et~al\mbox{.}(2024)]%
        {guo24}
\bibfield{author}{\bibinfo{person}{Qian Guo}, \bibinfo{person}{Denis Nabokov},
  \bibinfo{person}{Elias Suvanto}, {and} \bibinfo{person}{Thomas Johansson}.}
  \bibinfo{year}{2024}\natexlab{}.
\newblock \showarticletitle{Key Recovery Attacks on Approximate Homomorphic
  Encryption with Non-Worst-Case Noise Flooding Countermeasures}. In
  \bibinfo{booktitle}{\emph{33rd USENIX Security Symposium}}.
\newblock


\bibitem[Gupta et~al\mbox{.}(2024)]%
        {sigma24}
\bibfield{author}{\bibinfo{person}{Kanav Gupta}, \bibinfo{person}{Neha
  Jawalkar}, \bibinfo{person}{Ananta Mukherjee}, \bibinfo{person}{Nishanth
  Chandran}, \bibinfo{person}{Divya Gupta}, \bibinfo{person}{Ashish Panwar},
  {and} \bibinfo{person}{Rahul Sharma}.} \bibinfo{year}{2024}\natexlab{}.
\newblock \showarticletitle{{SIGMA}: Secure {GPT} Inference with Function
  Secret Sharing}.
\newblock \bibinfo{journal}{\emph{Proceedings on Privacy Enhancing
  Technologies}} \bibinfo{volume}{2024}, \bibinfo{number}{4}
  (\bibinfo{year}{2024}).
\newblock


\bibitem[Halevi and Shoup(2014)]%
        {hs14}
\bibfield{author}{\bibinfo{person}{Shai Halevi} {and} \bibinfo{person}{Victor
  Shoup}.} \bibinfo{year}{2014}\natexlab{}.
\newblock \bibinfo{title}{Algorithms in {HElib}}.
\newblock \bibinfo{howpublished}{Cryptology ePrint Archive, Paper 2014/106}.
\newblock


\bibitem[Hall et~al\mbox{.}(1999)]%
        {hall99}
\bibfield{author}{\bibinfo{person}{Chris Hall}, \bibinfo{person}{Ian Goldberg},
  {and} \bibinfo{person}{Bruce Schneier}.} \bibinfo{year}{1999}\natexlab{}.
\newblock \showarticletitle{Reaction Attacks against Several Public-Key
  Cryptosystems}. In \bibinfo{booktitle}{\emph{Information and Communication
  Security -- ICICS '99}}.
\newblock


\bibitem[Hao et~al\mbox{.}(2022)]%
        {iron22}
\bibfield{author}{\bibinfo{person}{Meng Hao}, \bibinfo{person}{Hongwei Li},
  \bibinfo{person}{Hanxiao Chen}, \bibinfo{person}{Pengzhi Xing},
  \bibinfo{person}{Guowen Xu}, {and} \bibinfo{person}{Tianwei Zhang}.}
  \bibinfo{year}{2022}\natexlab{}.
\newblock \showarticletitle{Iron: Private Inference on Transformers}. In
  \bibinfo{booktitle}{\emph{Advances in Neural Information Processing Systems
  (NeurIPS)}}.
\newblock


\bibitem[Jayashankar et~al\mbox{.}(2026)]%
        {cerium26}
\bibfield{author}{\bibinfo{person}{Siddharth Jayashankar},
  \bibinfo{person}{Joshua Kim}, \bibinfo{person}{Michael~B. Sullivan},
  \bibinfo{person}{Wenting Zheng}, {and} \bibinfo{person}{Dimitrios
  Skarlatos}.} \bibinfo{year}{2026}\natexlab{}.
\newblock \showarticletitle{Cerium: A Multi-{GPU} Framework for Terabyte-Scale
  Encrypted Inference}. In \bibinfo{booktitle}{\emph{ACM SIGOPS Symposium on
  Operating Systems Principles (SOSP)}}.
\newblock


\bibitem[jie Lu et~al\mbox{.}(2025)]%
        {bumblebee25}
\bibfield{author}{\bibinfo{person}{Wen jie Lu}, \bibinfo{person}{Zhicong
  Huang}, \bibinfo{person}{Zhen Gu}, \bibinfo{person}{Jingyu Li},
  \bibinfo{person}{Jian Liu}, \bibinfo{person}{Cheng Hong},
  \bibinfo{person}{Kui Ren}, \bibinfo{person}{Tao Wei}, {and}
  \bibinfo{person}{WenGuang Chen}.} \bibinfo{year}{2025}\natexlab{}.
\newblock \showarticletitle{{BumbleBee}: Secure Two-party Inference Framework
  for Large Transformers}. In \bibinfo{booktitle}{\emph{Network and Distributed
  System Security Symposium (NDSS)}}.
\newblock


\bibitem[jie Lu et~al\mbox{.}(2021)]%
        {pegasus21}
\bibfield{author}{\bibinfo{person}{Wen jie Lu}, \bibinfo{person}{Zhicong
  Huang}, \bibinfo{person}{Cheng Hong}, \bibinfo{person}{Yiping Ma}, {and}
  \bibinfo{person}{Hunter Qu}.} \bibinfo{year}{2021}\natexlab{}.
\newblock \showarticletitle{{PEGASUS}: Bridging Polynomial and Non-polynomial
  Evaluations in Homomorphic Encryption}. In \bibinfo{booktitle}{\emph{IEEE
  Symposium on Security and Privacy (S\&P)}}.
\newblock


\bibitem[Jovanovi{\'c} et~al\mbox{.}(2022)]%
        {phoenix22}
\bibfield{author}{\bibinfo{person}{Nikola Jovanovi{\'c}}, \bibinfo{person}{Marc
  Fischer}, \bibinfo{person}{Samuel Steffen}, {and} \bibinfo{person}{Martin
  Vechev}.} \bibinfo{year}{2022}\natexlab{}.
\newblock \showarticletitle{Private and Reliable Neural Network Inference}. In
  \bibinfo{booktitle}{\emph{Proceedings of the ACM SIGSAC Conference on
  Computer and Communications Security (CCS)}}.
\newblock


\bibitem[Jung et~al\mbox{.}(2021)]%
        {jung21}
\bibfield{author}{\bibinfo{person}{Wonkyung Jung}, \bibinfo{person}{Sangpyo
  Kim}, \bibinfo{person}{Jung~Ho Ahn}, \bibinfo{person}{Jung~Hee Cheon}, {and}
  \bibinfo{person}{Younho Lee}.} \bibinfo{year}{2021}\natexlab{}.
\newblock \showarticletitle{Over 100x Faster Bootstrapping in Fully Homomorphic
  Encryption through Memory-centric Optimization with {GPU}s}.
\newblock \bibinfo{journal}{\emph{IACR Transactions on Cryptographic Hardware
  and Embedded Systems}} \bibinfo{volume}{2021}, \bibinfo{number}{4}
  (\bibinfo{year}{2021}).
\newblock


\bibitem[Kanpak and Unat(2026)]%
        {arhe26}
\bibfield{author}{\bibinfo{person}{Halil~Ibrahim Kanpak} {and}
  \bibinfo{person}{Didem Unat}.} \bibinfo{year}{2026}\natexlab{}.
\newblock \bibinfo{title}{Static Bootstrap Placement for Encrypted Language
  Model Decoding}.
\newblock
\newblock
\showeprint[arxiv]{2610.04912}~[cs.CR]


\bibitem[Li and Micciancio(2021)]%
        {limicciancio21}
\bibfield{author}{\bibinfo{person}{Baiyu Li} {and} \bibinfo{person}{Daniele
  Micciancio}.} \bibinfo{year}{2021}\natexlab{}.
\newblock \showarticletitle{On the Security of Homomorphic Encryption on
  Approximate Numbers}. In \bibinfo{booktitle}{\emph{Advances in Cryptology --
  EUROCRYPT 2021}}.
\newblock
\urldef\tempurl%
\url{https://doi.org/10.1007/978-3-030-77870-5_23}
\showDOI{\tempurl}


\bibitem[Li et~al\mbox{.}(2022)]%
        {lmss22}
\bibfield{author}{\bibinfo{person}{Baiyu Li}, \bibinfo{person}{Daniele
  Micciancio}, \bibinfo{person}{Mark Schultz-Wu}, {and}
  \bibinfo{person}{Jessica Sorrell}.} \bibinfo{year}{2022}\natexlab{}.
\newblock \showarticletitle{Securing Approximate Homomorphic Encryption Using
  Differential Privacy}. In \bibinfo{booktitle}{\emph{Advances in Cryptology --
  CRYPTO 2022}}.
\newblock
\urldef\tempurl%
\url{https://doi.org/10.1007/978-3-031-15802-5_20}
\showDOI{\tempurl}


\bibitem[Lim et~al\mbox{.}(2026)]%
        {hyperion26}
\bibfield{author}{\bibinfo{person}{Lawrence Lim}, \bibinfo{person}{Jiaming
  Liu}, \bibinfo{person}{Vikas Kalagi}, \bibinfo{person}{Divyakant Agrawal},
  {and} \bibinfo{person}{Amr~El Abbadi}.} \bibinfo{year}{2026}\natexlab{}.
\newblock \showarticletitle{Hyperion: Private Token Sampling with Homomorphic
  Encryption}. In \bibinfo{booktitle}{\emph{Proceedings of the 64th Annual
  Meeting of the Association for Computational Linguistics (ACL)}}.
\newblock


\bibitem[Ma et~al\mbox{.}(2025)]%
        {ma25}
\bibfield{author}{\bibinfo{person}{Shihe Ma}, \bibinfo{person}{Tairong Huang},
  \bibinfo{person}{Anyu Wang}, {and} \bibinfo{person}{Xiaoyun Wang}.}
  \bibinfo{year}{2025}\natexlab{}.
\newblock \showarticletitle{Practical Dense-Key Bootstrapping with Subring
  Secret Encapsulation}. In \bibinfo{booktitle}{\emph{Advances in Cryptology --
  ASIACRYPT 2025}}.
\newblock


\bibitem[Manulis and Nguyen(2024)]%
        {manulis24}
\bibfield{author}{\bibinfo{person}{Mark Manulis} {and}
  \bibinfo{person}{J{\'e}r{\^o}me Nguyen}.} \bibinfo{year}{2024}\natexlab{}.
\newblock \showarticletitle{Fully Homomorphic Encryption Beyond {IND-CCA1}
  Security: Integrity Through Verifiability}. In
  \bibinfo{booktitle}{\emph{Advances in Cryptology -- EUROCRYPT 2024}}.
\newblock


\bibitem[{MATZOV}(2022)]%
        {matzov22}
\bibfield{author}{\bibinfo{person}{{MATZOV}}.} \bibinfo{year}{2022}\natexlab{}.
\newblock \bibinfo{title}{Report on the Security of {LWE}: Improved Dual
  Lattice Attack}.
\newblock \bibinfo{howpublished}{Technical report, Zenodo}.
\newblock


\bibitem[Mazzone et~al\mbox{.}(2025)]%
        {ranking25}
\bibfield{author}{\bibinfo{person}{Federico Mazzone}, \bibinfo{person}{Maarten
  Everts}, \bibinfo{person}{Florian Hahn}, {and} \bibinfo{person}{Andreas
  Peter}.} \bibinfo{year}{2025}\natexlab{}.
\newblock \bibinfo{title}{Efficient Ranking, Order Statistics, and Sorting
  under {CKKS}}.
\newblock
\newblock
\showeprint[arxiv]{2412.15126}~[cs.CR]


\bibitem[McDonald and {Bar Or}(2025)]%
        {whisperleak25}
\bibfield{author}{\bibinfo{person}{Geoff McDonald} {and}
  \bibinfo{person}{Jonathan {Bar Or}}.} \bibinfo{year}{2025}\natexlab{}.
\newblock \bibinfo{title}{Whisper Leak: A Side-Channel Attack on Large Language
  Models}.
\newblock
\newblock
\showeprint[arxiv]{2511.03675}~[cs.CR]


\bibitem[Meulemeester et~al\mbox{.}(2026)]%
        {batteringram26}
\bibfield{author}{\bibinfo{person}{Jesse~De Meulemeester},
  \bibinfo{person}{David Oswald}, \bibinfo{person}{Ingrid Verbauwhede}, {and}
  \bibinfo{person}{Jo~Van Bulck}.} \bibinfo{year}{2026}\natexlab{}.
\newblock \showarticletitle{Battering {RAM}: Low-Cost Interposer Attacks on
  Confidential Computing via Dynamic Memory Aliasing}. In
  \bibinfo{booktitle}{\emph{IEEE Symposium on Security and Privacy (S\&P)}}.
\newblock


\bibitem[Moon et~al\mbox{.}(2025)]%
        {thor25}
\bibfield{author}{\bibinfo{person}{Jungho Moon}, \bibinfo{person}{Dongwoo Yoo},
  \bibinfo{person}{Xiaoqian Jiang}, {and} \bibinfo{person}{Miran Kim}.}
  \bibinfo{year}{2025}\natexlab{}.
\newblock \showarticletitle{{THOR}: Secure Transformer Inference with
  Homomorphic Encryption}. In \bibinfo{booktitle}{\emph{Proceedings of the ACM
  SIGSAC Conference on Computer and Communications Security (CCS)}}.
\newblock
\urldef\tempurl%
\url{https://doi.org/10.1145/3719027.3765150}
\showDOI{\tempurl}


\bibitem[Oh and Kim(2026)]%
        {ckkstream26}
\bibfield{author}{\bibinfo{person}{Yongwoo Oh} {and}
  \bibinfo{person}{Hyoungshick Kim}.} \bibinfo{year}{2026}\natexlab{}.
\newblock \bibinfo{title}{{CKKStream}: Memory-Efficient Fully Homomorphic {LLM}
  Inference via Quantized Plaintext Streaming}.
\newblock
\newblock
\showeprint[arxiv]{2612.19702}~[cs.CR]


\bibitem[Ouyang et~al\mbox{.}(2026)]%
        {tenms26}
\bibfield{author}{\bibinfo{person}{Rending Ouyang}, \bibinfo{person}{Jian Liu},
  \bibinfo{person}{Peimin Gao}, \bibinfo{person}{Pan Xiao},
  \bibinfo{person}{Heng Zhang}, \bibinfo{person}{Man~Ho Au},
  \bibinfo{person}{Cong Zhang}, \bibinfo{person}{Kui Ren}, {and}
  \bibinfo{person}{Chun Chen}.} \bibinfo{year}{2026}\natexlab{}.
\newblock \bibinfo{title}{{CKKS} Bootstrapping in Less Than 10ms}.
\newblock \bibinfo{howpublished}{Cryptology ePrint Archive, Paper 2026/2119}.
\newblock


\bibitem[Pang et~al\mbox{.}(2024)]%
        {bolt24}
\bibfield{author}{\bibinfo{person}{Qi Pang}, \bibinfo{person}{Jinhao Zhu},
  \bibinfo{person}{Helen M{\"o}llering}, \bibinfo{person}{Wenting Zheng}, {and}
  \bibinfo{person}{Thomas Schneider}.} \bibinfo{year}{2024}\natexlab{}.
\newblock \showarticletitle{{BOLT}: Privacy-Preserving, Accurate and Efficient
  Inference for Transformers}. In \bibinfo{booktitle}{\emph{IEEE Symposium on
  Security and Privacy (S\&P)}}.
\newblock


\bibitem[Park et~al\mbox{.}(2025)]%
        {powerformer25}
\bibfield{author}{\bibinfo{person}{Dongjin Park}, \bibinfo{person}{Eunsang
  Lee}, {and} \bibinfo{person}{Joon-Woo Lee}.} \bibinfo{year}{2025}\natexlab{}.
\newblock \showarticletitle{Powerformer: Efficient and High-Accuracy
  Privacy-Preserving Language Model with Homomorphic Encryption}. In
  \bibinfo{booktitle}{\emph{Proceedings of the 63rd Annual Meeting of the
  Association for Computational Linguistics (ACL)}}.
\newblock
\urldef\tempurl%
\url{https://doi.org/10.18653/v1/2025.acl-long.543}
\showDOI{\tempurl}


\bibitem[Park et~al\mbox{.}(2026)]%
        {sylph26}
\bibfield{author}{\bibinfo{person}{Jaiyoung Park}, \bibinfo{person}{Sejin
  Park}, \bibinfo{person}{Jai~Hyun Park}, \bibinfo{person}{Jung~Ho Ahn},
  \bibinfo{person}{Jung~Hee Cheon}, \bibinfo{person}{Guillaume Hanrot},
  \bibinfo{person}{Jung~Woo Kim}, \bibinfo{person}{Minje Park}, {and}
  \bibinfo{person}{Damien Stehl{\'e}}.} \bibinfo{year}{2026}\natexlab{}.
\newblock \bibinfo{title}{Scaling up {FHE}-based Privacy-Preserving {ML}:
  Higher Throughput, Longer Inputs for {LLama-3-8B}}.
\newblock
\newblock
\showeprint[arxiv]{2601.18511}~[cs.CR]


\bibitem[Rho et~al\mbox{.}(2025)]%
        {rho25}
\bibfield{author}{\bibinfo{person}{Donghwan Rho}, \bibinfo{person}{Taeseong
  Kim}, \bibinfo{person}{Minje Park}, \bibinfo{person}{Jung~Woo Kim},
  \bibinfo{person}{Hyunsik Chae}, \bibinfo{person}{Ernest~K. Ryu}, {and}
  \bibinfo{person}{Jung~Hee Cheon}.} \bibinfo{year}{2025}\natexlab{}.
\newblock \showarticletitle{Encryption-Friendly {LLM} Architecture}. In
  \bibinfo{booktitle}{\emph{International Conference on Learning
  Representations (ICLR)}}.
\newblock


\bibitem[Santato and Zanotto(2026)]%
        {santato26}
\bibfield{author}{\bibinfo{person}{Giacomo Santato} {and}
  \bibinfo{person}{Riccardo Zanotto}.} \bibinfo{year}{2026}\natexlab{}.
\newblock \bibinfo{title}{How (not) to Switch {FHE} Schemes: Framework and
  Attacks in the {IND-CPA-D} Model}.
\newblock \bibinfo{howpublished}{Cryptology ePrint Archive, Paper 2026/285}.
\newblock


\bibitem[Vaswani et~al\mbox{.}(2017)]%
        {vaswani17}
\bibfield{author}{\bibinfo{person}{Ashish Vaswani}, \bibinfo{person}{Noam
  Shazeer}, \bibinfo{person}{Niki Parmar}, \bibinfo{person}{Jakob Uszkoreit},
  \bibinfo{person}{Llion Jones}, \bibinfo{person}{Aidan~N. Gomez},
  \bibinfo{person}{{\L}ukasz Kaiser}, {and} \bibinfo{person}{Illia
  Polosukhin}.} \bibinfo{year}{2017}\natexlab{}.
\newblock \showarticletitle{Attention Is All You Need}. In
  \bibinfo{booktitle}{\emph{Advances in Neural Information Processing Systems
  (NeurIPS)}}.
\newblock


\bibitem[Vaudenay(2002)]%
        {vaudenay02}
\bibfield{author}{\bibinfo{person}{Serge Vaudenay}.}
  \bibinfo{year}{2002}\natexlab{}.
\newblock \showarticletitle{Security Flaws Induced by {CBC} Padding --
  Applications to {SSL}, {IPSEC}, {WTLS}...}. In
  \bibinfo{booktitle}{\emph{Advances in Cryptology -- EUROCRYPT 2002}}.
\newblock


\bibitem[Viand et~al\mbox{.}(2023)]%
        {viand23}
\bibfield{author}{\bibinfo{person}{Alexander Viand}, \bibinfo{person}{Christian
  Knabenhans}, {and} \bibinfo{person}{Anwar Hithnawi}.}
  \bibinfo{year}{2023}\natexlab{}.
\newblock \bibinfo{title}{Verifiable Fully Homomorphic Encryption}.
\newblock
\newblock
\showeprint[arxiv]{2301.07041}~[cs.CR]


\bibitem[Weiss et~al\mbox{.}(2024)]%
        {weiss24}
\bibfield{author}{\bibinfo{person}{Roy Weiss}, \bibinfo{person}{Daniel
  Ayzenshteyn}, \bibinfo{person}{Guy Amit}, {and} \bibinfo{person}{Yisroel
  Mirsky}.} \bibinfo{year}{2024}\natexlab{}.
\newblock \showarticletitle{What Was Your Prompt? {A} Remote Keylogging Attack
  on {AI} Assistants}. In \bibinfo{booktitle}{\emph{33rd USENIX Security
  Symposium}}.
\newblock


\bibitem[You et~al\mbox{.}(2026)]%
        {turbofhe26}
\bibfield{author}{\bibinfo{person}{Honghui You}, \bibinfo{person}{Haoping
  Yang}, \bibinfo{person}{Wenzhe Wang}, {and} \bibinfo{person}{Lei Ju}.}
  \bibinfo{year}{2026}\natexlab{}.
\newblock \bibinfo{title}{{TurboFHE}: An Efficient and Scalable Multi-{GPU}
  Framework for Homomorphic {LLM} Inference}.
\newblock
\newblock
\showeprint[arxiv]{2611.29244}~[cs.CR]


\bibitem[Yu et~al\mbox{.}(2026a)]%
        {rosetta26}
\bibfield{author}{\bibinfo{person}{Jiangrui Yu}, \bibinfo{person}{Baosheng
  Zhang}, \bibinfo{person}{Liang Kong}, \bibinfo{person}{Lin Ding},
  \bibinfo{person}{Yi Chen}, \bibinfo{person}{Ye Yu}, \bibinfo{person}{Mingzhe
  Zhang}, {and} \bibinfo{person}{Meng Li}.} \bibinfo{year}{2026}\natexlab{a}.
\newblock \showarticletitle{{ROSETTA}: Efficient and Accurate
  Privacy-Preserving {LLM} Decoding via Hybrid {CKKS/TFHE} Evaluation}. In
  \bibinfo{booktitle}{\emph{Proceedings of the ACM SIGSAC Conference on
  Computer and Communications Security (CCS)}}.
\newblock
\urldef\tempurl%
\url{https://doi.org/10.1145/3830454.3846549}
\showDOI{\tempurl}


\bibitem[Yu et~al\mbox{.}(2026b)]%
        {cachemir26}
\bibfield{author}{\bibinfo{person}{Ye Yu}, \bibinfo{person}{Yifan Zhou},
  \bibinfo{person}{Yi Chen}, \bibinfo{person}{Pedro Soto},
  \bibinfo{person}{Wenjie Xiong}, {and} \bibinfo{person}{Meng Li}.}
  \bibinfo{year}{2026}\natexlab{b}.
\newblock \bibinfo{title}{Cachemir: Fully Homomorphic Encrypted Inference of
  Generative Large Language Model with {KV} Cache}.
\newblock
\newblock
\showeprint[arxiv]{2602.11470}~[cs.CR]


\bibitem[Zhang et~al\mbox{.}(2026)]%
        {cryptogen26}
\bibfield{author}{\bibinfo{person}{Hedong Zhang}, \bibinfo{person}{Neusha
  Javidnia}, \bibinfo{person}{Shweta Pardeshi}, \bibinfo{person}{Qian Lou},
  {and} \bibinfo{person}{Farinaz Koushanfar}.} \bibinfo{year}{2026}\natexlab{}.
\newblock \bibinfo{title}{{CryptoGen}: Secure Transformer Generation with
  Encrypted {KV}-Cache Reuse}.
\newblock
\newblock
\showeprint[arxiv]{2602.08798}~[cs.CR]


\bibitem[Zhang et~al\mbox{.}(2025b)]%
        {nexus25}
\bibfield{author}{\bibinfo{person}{Jiawen Zhang}, \bibinfo{person}{Xinpeng
  Yang}, \bibinfo{person}{Lipeng He}, \bibinfo{person}{Kejia Chen},
  \bibinfo{person}{Wen jie Lu}, \bibinfo{person}{Yinghao Wang},
  \bibinfo{person}{Xiaoyang Hou}, \bibinfo{person}{Jian Liu},
  \bibinfo{person}{Kui Ren}, {and} \bibinfo{person}{Xiaohu Yang}.}
  \bibinfo{year}{2025}\natexlab{b}.
\newblock \showarticletitle{Secure Transformer Inference Made Non-interactive}.
  In \bibinfo{booktitle}{\emph{Network and Distributed System Security
  Symposium (NDSS)}}.
\newblock


\bibitem[Zhang et~al\mbox{.}(2025a)]%
        {moai25}
\bibfield{author}{\bibinfo{person}{Linru Zhang}, \bibinfo{person}{Xiangning
  Wang}, \bibinfo{person}{Jun~Jie Sim}, \bibinfo{person}{Zhicong Huang},
  \bibinfo{person}{Jiahao Zhong}, \bibinfo{person}{Huaxiong Wang},
  \bibinfo{person}{Pu Duan}, {and} \bibinfo{person}{Kwok-Yan Lam}.}
  \bibinfo{year}{2025}\natexlab{a}.
\newblock \bibinfo{title}{{MOAI}: Module-Optimizing Architecture for
  Non-Interactive Secure Transformer Inference}.
\newblock \bibinfo{howpublished}{Cryptology ePrint Archive, Paper 2025/991}.
\newblock


\bibitem[Zimerman et~al\mbox{.}(2024)]%
        {powersoftmax24}
\bibfield{author}{\bibinfo{person}{Itamar Zimerman}, \bibinfo{person}{Allon
  Adir}, \bibinfo{person}{Ehud Aharoni}, \bibinfo{person}{Matan Avitan},
  \bibinfo{person}{Moran Baruch}, \bibinfo{person}{Nir Drucker},
  \bibinfo{person}{Jenny Lerner}, \bibinfo{person}{Ramy Masalha},
  \bibinfo{person}{Reut Meiri}, {and} \bibinfo{person}{Omri Soceanu}.}
  \bibinfo{year}{2024}\natexlab{}.
\newblock \bibinfo{title}{Power-Softmax: Towards Secure {LLM} Inference over
  Encrypted Data}.
\newblock
\newblock
\showeprint[arxiv]{2410.09457}~[cs.LG]


\bibitem[Zirilli et~al\mbox{.}(2026)]%
        {perseus26}
\bibfield{author}{\bibinfo{person}{Alessandro Zirilli}, \bibinfo{person}{Davide
  Marincione}, \bibinfo{person}{Evgenios~M. Kornaropoulos},
  \bibinfo{person}{Giuseppe Ateniese}, {and} \bibinfo{person}{Emanuele
  Rodol{\`a}}.} \bibinfo{year}{2026}\natexlab{}.
\newblock \bibinfo{title}{Perseus: A Full-Stack System for Homomorphic Model
  Inference}.
\newblock
\newblock
\showeprint[arxiv]{2611.04488}~[cs.CR]


\end{thebibliography}

\appendix
\section{Wire Protocol and Artifact}
\label{app:wire}

\para{Native client--server wire.} A request on the engine-native Unix socket
sends a 16-byte mode/trial header, $(p,g)$, and $p$ prompt tokens of
$(80+10N)\cdot 4$ bytes (80 public seed words plus two 5-limb pages of
$N=65{,}536$ 32-bit words). In compact production mode (mode 2), the engine
returns a step count, $p+g-1$ 40-byte public telemetry headers (GPU time,
arena VRAM, CUDA-graph state), and $g$ tokens of $17\cdot 841\cdot 4 =
57{,}188$\,bytes. Audited mode (mode 3) additionally returns encrypted
selectors and logits (\SI{8.05}{MiB/tok}) for offline KL/RMSE verification.

\para{Artifact and reproducibility.} The \sys repository bundles the complete
Rust/CUDA decode and 32-layer batched-prefill sources, all 12 companion
CUDA/C++ decoder libraries and CPU keygen/export tools, unified patches against
stock upstream Perseus~\cite{perseus26} (commit \code{d9783ed8}), weight-free
polynomial/rotation schedules, a deterministic Hugging Face weight-to-table
exporter (\code{export/}), a reproducible Lattice Estimator audit script
(\code{security/}), widened Chebyshev tables, end-to-end build/reproduction
scripts, and the offline quality auditor (licensed under Apache-2.0 for
original additions). Reproducing everything on GPU requires only a stock
upstream Perseus checkout (BUSL-1.1) and the frozen Meta Llama-3.1-8B-Instruct
weights (Meta Llama 3.1 Community License).

\section{Private LLM Card Summary}
\label{app:plcs}

\vspace{-2pt}
\noindent\footnotesize
\setlength{\tabcolsep}{3pt}
\renewcommand{\arraystretch}{0.94}
\begin{tabular}{@{}l>{\raggedright\arraybackslash}p{0.80\columnwidth}@{}}
\toprule
Axis & \sys Specification (PLCS format~\cite{sok26}) \\
\midrule
\textbf{Model} & Frozen Llama-3.1-8B-Instruct (32L, $d{=}4096$, $V{=}128{,}256$), greedy, $\mathrm{ctx}\le 512$, single-BOS invariant. \\
\textbf{Crypto} & RNS-CKKS \code{n32sph} ($N{=}2^{16}$, $\log_2(QP){=}1730$, ternary, $h{=}32$ bottom); subring $D{=}4096$ ($d_{\mathrm{num}}{=}2$, 80\,b); TFHE ($n_{\mathrm{lwe}}{=}840$ bin, $n_{\mathrm{br}}{=}2048$ tern); $\ge 129.3$\,b \code{BDGL16}, $\ge 133.5$\,b \code{MATZOV} (TFHE/subring), $95.2$\,b Core-SVP; IND-CPA. \\
\textbf{System} & 1$\times$ B200 (\SI{168.1}{GiB} peak / \SI{167.6}{GiB} steady); \SI{7.70}{GB} per-client keys; 0 rounds; 66 decoder lifts; 28.6K-node argmax graph; \SI{57.2}{kB/tok} output (\SI{0.65}{ms} decrypt). \\
\textbf{Eval} & \SI{945.65}{ms/tok} (1.057\tok) compact (\SI{945.58}{ms}, 1.058\tok widened); \SI{46.9}{s} 32L batched 128t prefill (\SI{80.6}{s} single-proc.\ joint $128\to 32$, 79/79 BF16); 698/698 tie pass; \LargeTokens-tok FP64 \LargeFheFpPct\% TF dis.\ (BF16 \LargeBfFpPct\%), \LargeFrFhePct\% FR exact (BF16 \LargeFrBfPct\%); \LargeTotalCompact/\LargeTotalCompact\ compact exact. \\
\bottomrule
\end{tabular}

\end{document}